\documentclass[12pt]{article}
\pdfoutput=1
\usepackage{tcolorbox}
\usepackage{booktabs}
\usepackage{array}
\usepackage{tabularx}
\usepackage{adjustbox}
\usepackage{jheppub}
\makeatletter
\def\@fpheader{\bigskip\relax}
\makeatother
\usepackage{multirow}
\usepackage[utf8]{inputenc}
\usepackage[english]{babel}
\usepackage{amssymb}
\usepackage{amsmath}
\usepackage{amsfonts}
\usepackage{amsthm}
\usepackage{mathtools}
\usepackage{graphicx}
\usepackage{float}
\usepackage{dsfont} 
\usepackage{cancel}
\usepackage{enumitem}
\usepackage{appendix}
\usepackage{simplewick}
\usepackage{bbm}
\usepackage{bbold}
\usepackage{xcolor}
\usepackage{physics}
\usepackage{pdflscape}
\usepackage[normalem]{ulem}
\usepackage{hyperref}
\usepackage{tikz-feynman}
 \tikzfeynmanset{compat=1.0.0}

 \usepackage{hyperref}
 \hypersetup{
    colorlinks=true,
    linkcolor=blue,
    citecolor=blue,
    urlcolor=blue
}
\title{Observational effects of the $S^2\times S^2$ saddle}
\author[1]{Shradha Ramakrishnan}\author[2]{and Ben Freivogel}
\affiliation[1]{Institute for Theoretical Physics, Utrecht University, 3584 CC Utrecht, The Netherlands}
\affiliation[2]{ITFA and GRAPPA, University of Amsterdam, Science Park 904, 1098 XH
Amsterdam, the Netherlands}

\abstract{The initial conditions of our universe may leave observable imprints on cosmological correlation functions, particularly at the largest scales. Motivated by the Hartle–Hawking no-boundary proposal, we investigate the consequences of an initial Nariai geometry, whose Euclidean continuation is $S^2\times S^2$, evolving into an asymptotically four-dimensional de Sitter spacetime. We compute the two-point function of a massless probe scalar field and find that the resulting late-time two-point function retains information about the initial Nariai geometry, despite the subsequent evolution towards $dS_4$.
 We find subleading anisotropic corrections to the standard de Sitter correlator and distinguish between the contributions arising from scalar field fluctuations and those associated with the initial spatial geometry. In particular, the latter induces a geometric quadrupole that dominates over the inflaton-induced corrections, allowing us to constrain the duration of inflation required to suppress the initial anisotropies. We briefly discuss scenarios involving other light fields, particularly the axion, and their potential imprints on cosmological observables.
\begin{figure}[H]
    \centering
    \includegraphics[width=0.3\linewidth]{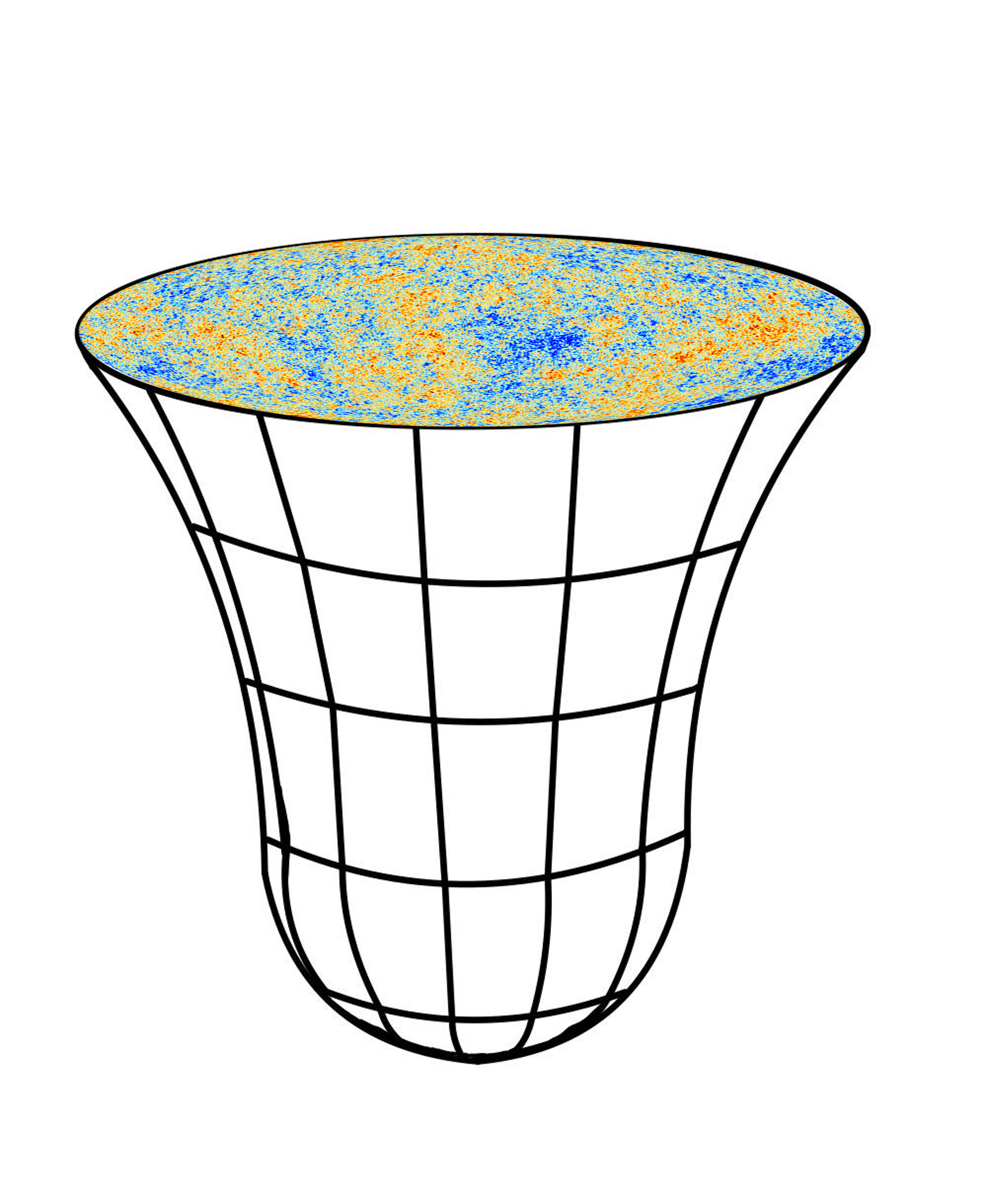}
\end{figure}

}

\begin{document}

\maketitle
\newpage

\section{Introduction}
A well-controlled theory of the initial conditions for the universe
does not yet exist. On the other hand, we may be able to observe
signatures of these initial conditions by observing the universe
on the largest scales. In particular, deviations from statistical
isotropy, nonstandard correlations between CMB multipoles, and
modifications to primordial correlation functions may provide
information about the geometry and quantum state of the early
universe.\\

\begin{figure}[H]\label{fig:nariai2ds}
    \centering
    \includegraphics[width=0.8\linewidth]{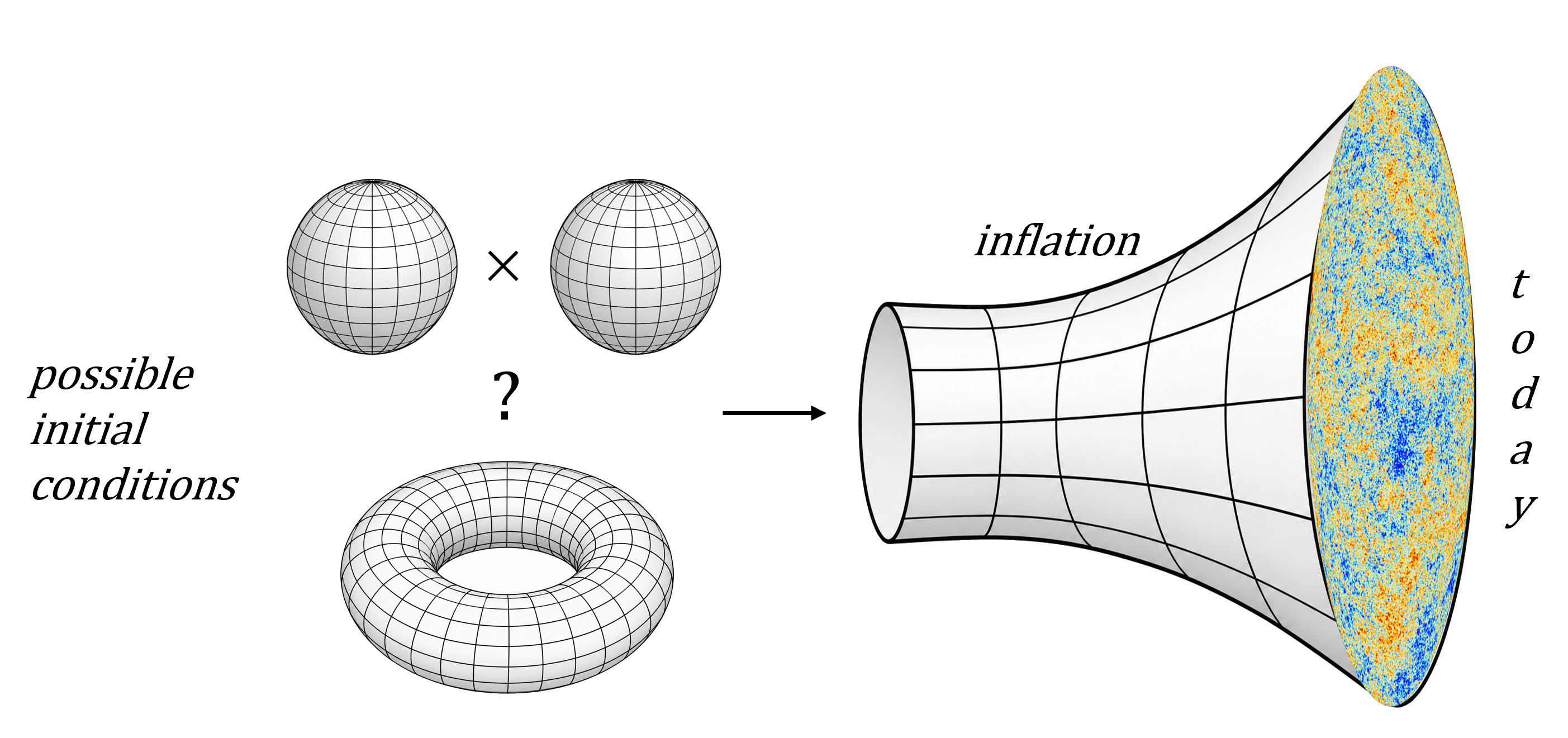}
    \caption{Schematic sketch of the scenario. There are different topologies that could contribute. In this work we begin with the $S^2\times S^2$ saddle, which is the Euclidean continuation of $dS_2\times S^2$ (Nariai black hole). The torus is an alternate initial condition proposed in \cite{Godet:2026topology}.}
    \label{fig: scenario}
\end{figure}

We consider the following scenario: the universe begins as an
approximate 2-dimensional de Sitter space with a compact 2-sphere,
also known as the Nariai black hole. Part of the geometry evolves
into a 4-dimensional inflationary cosmology, where standard
slow-roll inflation occurs. We live in this part of the universe,
and in this paper we estimate the observational predictions of
this scenario (figure \ref{fig:nariai2ds}). 

Although inflation tends to dilute the effects of
nonstandard initial geometries, their signatures may remain
accessible if the duration of inflation is not significantly longer
than the minimum required to explain the observed universe
\cite{Freivogel:2005vv,Graham_2010,Blanco_Pillado_2010}.

The most well-investigated proposal for the initial conditions
of the universe is the Hartle--Hawking `no-boundary' proposal
\cite{Hartle:1983ai}, which gives a prescription for calculating
the initial conditions by summing over a certain class of
geometries. In the saddle point approximation to the no-boundary
wavefunction, the wavefunction takes the schematic form
\begin{equation}
    \psi \sim
    e^{S_{\rm HH}/2}\psi_{HH}
    + e^{S_{\rm \mathbb{C}P^2}/2}\psi_{\mathbb{C}P^2}
    + e^{S_{\rm N}/2}\psi_N
    + \dots
\end{equation}
Formally, if we compute correlation functions in this state,
and neglect interference terms between the different
semiclassical branches, the correlator is approximately
given by a sum of terms
\begin{equation}
    \langle \phi\phi\rangle
    \sim \frac{1}{\mathcal Z}
    \left[
    e^{S_{\rm HH}}\langle\phi\phi\rangle_{HH}
    + e^{S_{\rm \mathbb{C}P^2}}\langle\phi\phi\rangle_{\mathbb{C}P^2}
    + e^{S_{\rm N}}\langle\phi\phi\rangle_N
    + \dots
    \right],
\end{equation}
where $\mathcal Z$ denotes the corresponding normalization.
However, this quantity is not directly relevant to
observations. If the different components of the wavefunction
decohere, we will find ourselves in one of the semiclassical
histories. The correlator we observe will then be either
that predicted by the HH saddle or one of the others,
rather than a weighted average over the different histories.
\\

In the inflationary context, it is generally thought that
the leading contribution comes from the `Hartle--Hawking
saddle'. Here we focus on a naively subleading contribution:
the Nariai saddle. Its Euclidean continuation has topology
$S^2\times S^2$, distinguishing it from the conventional
four-sphere saddle. With a view towards calculating the
corrections to the CMB fluctuations, we calculate the
correlator of a massless scalar field in this background.
An important question is whether the late-time correlation
functions retain information about the initial Nariai
geometry, even when the spacetime subsequently approaches
ordinary four-dimensional de Sitter space.
\\

Our motivation to focus on this saddle is that there is
sufficient uncertainty in how to correctly estimate the
contributions of these different saddles that it is
well-motivated to take a phenomenological approach to the
problem. For example, Cotler and Jensen
\cite{Cotler:2025Norm} find a vanishing norm for the
no-boundary state at one-loop order in their asymptotically
de Sitter setup. This illustrates the subtleties involved
in defining the gravitational path integral and assigning
probabilities to different semiclassical geometries.
\\

Additionally, the phenomenological viability of the
conventional Hartle--Hawking saddle, particularly in the
context of slow-roll inflation, remains under debate
\cite{Maldacena:2024NoBoundary}.
Different prescriptions for defining the no-boundary
wavefunction and selecting the relevant saddles can lead
to different conclusions about the predicted cosmological
histories.
\\

The recent work of \cite{Ivo:2024ill} takes the perspective
that perhaps the Hartle--Hawking saddle does not contribute.
They considered the contribution of other subleading
saddles, corresponding to Coleman--de Luccia (CdL)
instantons. Within this perspective, we are computing a
different contribution to the wavefunction, arising from
the Nariai saddle. Whether the CdL saddle or the Nariai
saddle dominates depends on details of the potential;
the presence of the CdL saddle requires an additional
false vacuum, while the Nariai saddle does not.
\\

Our result can also be interpreted more generally: suppose
for some reason (Lorentzian dynamics, etc.) our patch of
the universe was approximately $dS_2\times S^2$ before
inflation began. Then the correlation functions we see
in the CMB may be described by our computations in this
work. In this interpretation, the initial Nariai geometry
serves as a concrete model of a pre-inflationary phase
with reduced spatial symmetry, independently of its
precise origin in the no-boundary wavefunction.
\subsection{Summary of results}
We briefly summarise our main results. We investigate the late-time
signatures of an initial Nariai geometry, $dS_2\times S^2$, evolving
into an asymptotically $dS_4$ spacetime. We start by solving the wave equation in the Nariai region, and properly normalising modes in three defined regions. We analytically continue the modes to the cosmological region, $x>1$. To match these modes to the large-$r$ $dS_4$ region, we define an intermediate $WKB$ regime which overlapped the cosmological Nariai region, and the large-$r$ region. We then compute the scalar two-point function in the asymptotic $dS_4$
region.

\begin{itemize}

    \item 
    We first verify that our construction reproduces the known
    $dS_2$ two-point function. In the asymptotic $dS_4$ region,
    the leading contribution reproduces the standard de Sitter
    two-point function, while subleading corrections retain
    information about the initial Nariai geometry. To isolate these contributions, we expand our result using Hilb's expansion in the small-angle regime, which, at fixed transverse separation, corresponds to an expansion in the inverse curvature radius of the two-sphere. The resulting corrections to the scalar power spectrum are organised in powers of the dimensionless parameter $(kL)^{-2}$, with $k$ the wavenumber and $L$ the de Sitter radius.

        \item 
    At late times, the corrections to the standard de Sitter
    power spectrum take the form
    \begin{equation}
        \frac{\delta\mathcal P_\phi}
        {\mathcal P_\phi^{(0)}}
        =\frac{5\mu^2-1}{4(kL)^2},
        \qquad
        \mu=\frac{k_\parallel}{k},
    \end{equation}
    where $L$ is the asymptotic de Sitter radius.
    The correction is suppressed by $(kL)^{-2}$ and depends on the angle
    between $\mathbf{k}$ and the preferred direction set by the initial
    two-sphere, so that the late-time power spectrum is no longer
    statistically isotropic.  

    \item
    The initial two-sphere gives rise to a curvature perturbation
    of the form
    \begin{equation}
        \zeta_{\rm geom}
        =-\frac{r_{\rm phys}^2}{12b^2}
        +\frac{r_{\rm phys}^2}{3b^2}P_2(\cos\theta),
    \end{equation}
    where $r_{\rm phys}$ is the physical size of our backward lightcone and $b$ is the physical radius of the two-sphere, both
    evaluated at the end of inflation. 
    The leading angular dependence
    consists of a monopole and a quadrupole. Requiring the geometric quadrupole
    to agree with observation, and using $b=Le^{N_e}$, yields a
    lower bound on the number of inflationary e-folds,
    \begin{equation}
        N_e\gtrsim
        \log\left(\frac{r_{\rm phys}}{L}\right)+5,
    \end{equation}
     Since $\log(r_{\rm phys}/L)$ is the minimal number of e-folds
    needed for the observable universe to originate from a single Hubble
    patch, this requires about five e-folds beyond the minimum. 

    \item 
    Comparing the geometric curvature perturbation with the
    correction to inflaton fluctuations, we find that independent of $b$, the geometric contribution to the quadrupole is parametrically
    larger. 

    \item
    We also briefly discuss alternative interpretations of the massless
    scalar as an axion or axion-like particle, which may lead
    to observable signatures through isocurvature perturbations
    or cosmic birefringence.

\end{itemize}

\paragraph{Relation to previous work: }

Calculating the effect of nonstandard initial conditions
on the CMB spectrum has been looked at before. For example, \cite{Graham_2010,Blanco_Pillado_2010}
considered the possibility that inflation may have begun
through a transition from a lower-dimensional vacuum,
with one spatial direction initially compact. They
investigated how the resulting anisotropic spatial
curvature and primordial fluctuations can produce
observable CMB signatures, including quadrupolar
anisotropies and correlations between different multipoles.
\\

Our work provides a complementary perspective by
explicitly constructing the scalar modes across the
Nariai and asymptotic $dS_4$ regions. We carefully
normalize the modes, analytically continue them across
the cosmological horizon, and match the solutions
through an intermediate WKB region. This allows us
to obtain the late-time two-point function and identify
subleading corrections inherited from the initial
Nariai geometry.
\\

Note that bra-ket wormholes \cite{Chen_2021} give
additional contributions to observables that cannot
generally be captured as corrections to an individual
semiclassical wavefunction. This interesting work is
somewhat orthogonal to our computations here, which
focus on scalar correlation functions within a
specified semiclassical background.

\subsection{Organisation of the paper}
Our paper is organised as follows,
In Section~\ref{sec:TheNariaiGeometry} and~\ref{sec:Waveequationindifferentregions}, we outline the method of calculating the two point function of our probe massless scalar field. This amounts to solving the scalar field wave equation in different regions on the $dS_2\times S^2$, and continuing the solutions appropriately. 
\\

In Section~\ref{sec:ScalarwaveequationinNariai}, we solve the wave equation explicitly, identifying normalized positive and negative frequency solutions. In Section~\ref{sec:WKBregion}, we define the overlap region between $dS_2\times S^2$ and large-$r$ $dS_4$. We solve the wave equation using the WKB approximation, which allows us to smoothly interpolate the solutions. This is necessary to properly normalise the solution in the large-$r$ $dS_4$ region. We then obtain the full continuation with proper normalisation in Section~\ref{sec:ContinuationofModes}. To test the continuation, in Section~\ref{sec:verifying2point} we verify a simple example of the two-point function and compare it with the known $dS_2$ result. 
\\

In Section~\ref{sec:2pntCMBregime}, we explicitly compute the equal-radius two-point function in the large-$r$ $dS_4$ region. We then compare this result with the standard de Sitter two-point function.  Since our probe scalar field was continued from the Nariai spacetime, in Section~\ref{sec:isolatingobservationalsignatures} we investigate the subleading corrections associated with this initial geometry. Then we compare the corrections to the inflaton-induced temperature fluctuations with the contribution arising directly from the spatial curvature of the initial two-sphere.

\section{The Nariai Geometry}\label{sec:TheNariaiGeometry}
The Nariai geometry arises as the near-horizon limit of
Schwarzschild--de Sitter spacetime when the black-hole and
cosmological horizons approach one another. In $d$ spacetime
dimensions, it has the product geometry
$dS_2\times S^{d-2}$, whose Euclidean continuation is
$S^2\times S^{d-2}$. The Lorentzian geometry has topology
$\mathbb{R}\times S^1\times S^{d-2}$ in global coordinates.
In four dimensions, the Nariai geometry can be embedded in
six-dimensional Minkowski space \cite{Wardell:2009un},
\begin{equation}
    ds_6^2=-dZ_0^2+\sum_{i=1}^{5}dZ_i^2,
\end{equation}
with embedding coordinates
\begin{equation}
\begin{aligned}
    Z_0 &= a\sinh\left(\frac{\tilde{\tau}}{a}\right),\\
    Z_1 &= a\cosh\left(\frac{\tilde{\tau}}{a}\right)\cos\psi,\\
    Z_2 &= a\cosh\left(\frac{\tilde{\tau}}{a}\right)\sin\psi,
\end{aligned}
\qquad
\begin{aligned}
    Z_3 &= a\sin\theta\cos\phi,\\
    Z_4 &= a\sin\theta\sin\phi,\\
    Z_5 &= a\cos\theta.
\end{aligned}
\end{equation}
The induced metric is
\begin{equation}
    ds^2=
    -d\tilde{\tau}^{\,2}
    +a^2\cosh^2\left(\frac{\tilde{\tau}}{a}\right)d\psi^2
    +a^2d\Omega_2^2,
\end{equation}
where $a$ is identified with the Nariai radius, which we will henceforth call $r_N$. For the four-dimensional
vacuum solution with positive cosmological constant,
\begin{equation}
    r_N^2=\frac{L_{dS}^2}{3},
\end{equation}
where $L_{dS}$ denotes the four-dimensional de Sitter
radius. Introducing $\mathcal{T}=\sqrt{3}\,\tilde{\tau}$,
the global metric can equivalently be written as
\begin{equation}
    ds^2=\frac{1}{3}
    \left[
    -d\mathcal{T}^2
    +L_{dS}^2
    \cosh^2\left(\frac{\mathcal{T}}{L_{dS}}\right)
    d\psi^2
    +L_{dS}^2d\Omega_2^2
    \right].
\end{equation}
Under the analytic continuation
$\tilde{\tau}=-i\tilde{\tau}_E$, the two-dimensional
de Sitter factor becomes a two-sphere, giving the
Euclidean geometry $S^2\times S^2$.
The Nariai metric may also be expressed in static-patch
coordinates as
\begin{equation}
    ds^2=r_N^2\left[
    -(1-x^2)d\tau^2
    +\frac{dx^2}{1-x^2}
    +d\Omega_2^2
    \right],
    \qquad -1<x<1.
\end{equation}
We now derive this form directly from the
Schwarzschild--de Sitter geometry, which also fixes the
coordinate transformations used in the subsequent
scalar-field calculation. The Schwarzschild--de Sitter metric is
\begin{equation}
    ds^2=-f(r)\,dt^2
    +\frac{dr^2}{f(r)}
    +r^2d\Omega_2^2,
\end{equation}
where the blackening factor can be expressed in terms of
the black-hole and cosmological horizon radii, $r_b$
and $r_c$, as
\begin{equation}
    f(r)=
    -\frac{(r-r_b)(r-r_c)(r+r_b+r_c)}
    {rL_{dS}^2}.
    \label{eq:SdS_blackening}
\end{equation}
Here $t\equiv t_{\rm Schw}$ is Schwarzschild time.
In the static region, $r_b<r<r_c$, the blackening
factor is positive. We consider the near-degenerate limit
$r_b\rightarrow r_c$. To resolve the region between
the two horizons, we introduce the dimensionless
coordinates
\begin{equation}
    \xi=\frac{r-r_b}{r_b},
    \qquad
    \epsilon=\frac{r_c-r_b}{r_b}.
\end{equation}
The blackening factor becomes
\begin{align}
    f(r)
    &=
    -\frac{r_b^2}{L_{dS}^2}
    \frac{3+\xi+\epsilon}{1+\xi}
    \xi(\xi-\epsilon)
    \nonumber\\
    &\simeq
    \frac{3r_b^2}{L_{dS}^2}
    \xi(\epsilon-\xi),
\end{align}
where the second line is the leading expression in
the near-degenerate limit. We now introduce
\begin{equation}
    \xi=\epsilon\rho,
    \qquad
    \rho=\frac{r-r_b}{r_c-r_b},
\end{equation}
so that the black-hole and cosmological horizons are
located at $\rho=0$ and $\rho=1$, respectively.
The blackening factor becomes
\begin{equation}
    f(r)\simeq
    \frac{3r_b^2}{L_{dS}^2}
    \epsilon^2\rho(1-\rho).
\end{equation}
To obtain a finite metric in the Nariai limit, we
simultaneously rescale Schwarzschild time according to
\begin{equation}
    \tau_N=\frac{\epsilon t}{r_b}
    =\frac{r_c-r_b}{r_b^2}\,t.
    \label{eq:Nariai_time}
\end{equation}
Using
\begin{equation}
    r=r_b(1+\epsilon\rho),
    \qquad
    dr=r_b\epsilon\,d\rho,
\end{equation}
and the degenerate-horizon relation
\begin{equation}
    r_b^2\longrightarrow\frac{L_{dS}^2}{3}
    \equiv r_N^2,
\end{equation}
we obtain the Nariai metric
\begin{equation}
    ds^2=r_N^2\left[
    -\rho(1-\rho)d\tau_N^2
    +\frac{d\rho^2}{\rho(1-\rho)}
    +d\Omega_2^2
    \right].
    \label{eq:Nariai_rho}
\end{equation}
Introducing
\begin{equation}
    x=2\rho-1,
    \qquad
    \tau=\frac{\tau_N}{2},
\end{equation}
we recover another form also used to describe the static patch,
\begin{equation}
    ds^2=r_N^2\left[
    -(1-x^2)d\tau^2
    +\frac{dx^2}{1-x^2}
    +d\Omega_2^2
    \right].
    \label{eq:Nariai_x}
\end{equation}
Finally, defining
\begin{equation}
    x=\tanh y,
\end{equation}
the metric becomes
\begin{equation}
    ds^2=r_N^2\left[
    \frac{-d\tau^2+dy^2}{\cosh^2 y}
    +d\Omega_2^2
    \right].
    \label{eq:Nariai_y}
\end{equation}
For convenience, we summarize the coordinate systems
used in our calculations in Table~\ref{tab:coords}.
In the following sections, the Nariai metrics are
written in units of the sphere radius $r_N$, so that
$r_N=1$ unless otherwise stated. From now on, we use the shorthand $L_{dS}\equiv L$ for the de Sitter radius. 

\begin{table}[H]
\centering
\renewcommand{\arraystretch}{2.2}
\begin{tabular}{@{}l l c@{}}
\toprule
Coordinate & Line element & Range\\
\midrule
$r$ (SdS$_4$)
& $\displaystyle
ds^2=-f(r)dt^2+\frac{dr^2}{f(r)}+r^2d\Omega_2^2$
& $r_b<r<r_c$\\
$\rho$ (Nariai)
& $\displaystyle
ds^2=-\rho(1-\rho)d\tau_N^2
+\frac{d\rho^2}{\rho(1-\rho)}
+d\Omega_2^2$
& $0<\rho<1$\\
$x$ (Nariai)
& $\displaystyle
ds^2=-(1-x^2)d\tau^2
+\frac{dx^2}{1-x^2}
+d\Omega_2^2$
& $-1<x<1$\\
$y$ (Nariai)
& $\displaystyle
ds^2=\frac{-d\tau^2+dy^2}{\cosh^2 y}
+d\Omega_2^2$
& $-\infty<y<\infty$\\
\bottomrule
\end{tabular}
\caption{Schwarzschild--de Sitter and the coordinate
systems used in its Nariai limit. The Nariai metrics
are expressed in units of the Nariai radius,
$r_N^2=L_{dS}^2/3$, with $r_N=1$.}
\label{tab:coords}
\end{table}

The corresponding coordinate transformations are
summarized in Table~\ref{tab:coord_maps}.

\begin{table}[H]
\centering
\renewcommand{\arraystretch}{2.2}
\begin{tabular}{@{}l l l@{}}
\toprule
Map & Radial coordinate & Time coordinate\\
\midrule
$r\to\rho$
& $\displaystyle \rho=\frac{r-r_b}{r_c-r_b}$
& $\displaystyle
\tau_N=\frac{r_c-r_b}{r_b^2}\,t$\\
$\rho\to x$
& $x=2\rho-1$
& $\tau_N=2\tau$\\
$x\to y$
& $x=\tanh y$
& $\tau$ unchanged\\
$r\to x$
& $\displaystyle
x=\frac{2r-r_b-r_c}{r_c-r_b}$
& $\displaystyle
\tau=\frac{r_c-r_b}{2r_b^2}\,t$\\
\bottomrule
\end{tabular}
\caption{Coordinate transformations between the
Schwarzschild--de Sitter and Nariai coordinate systems.}
\label{tab:coord_maps}
\end{table}
The corresponding frequencies satisfy
\begin{equation}
    \omega_t t=\omega_N\tau_N=\omega_\tau\tau,
\end{equation}
and hence
\begin{equation}
    \omega_\tau=2\omega_N,
    \qquad
    \omega_N=\frac{r_b^2}{r_c-r_b}\omega_t.
    \label{eq:frequency_relation}
\end{equation}
These relations will be important when normalizing
and analytically continuing the scalar modes.
\section{Wave equation in different regions}\label{sec:Waveequationindifferentregions}
\begin{figure}[H]
   \centering
   \includegraphics[width=.6\textwidth]{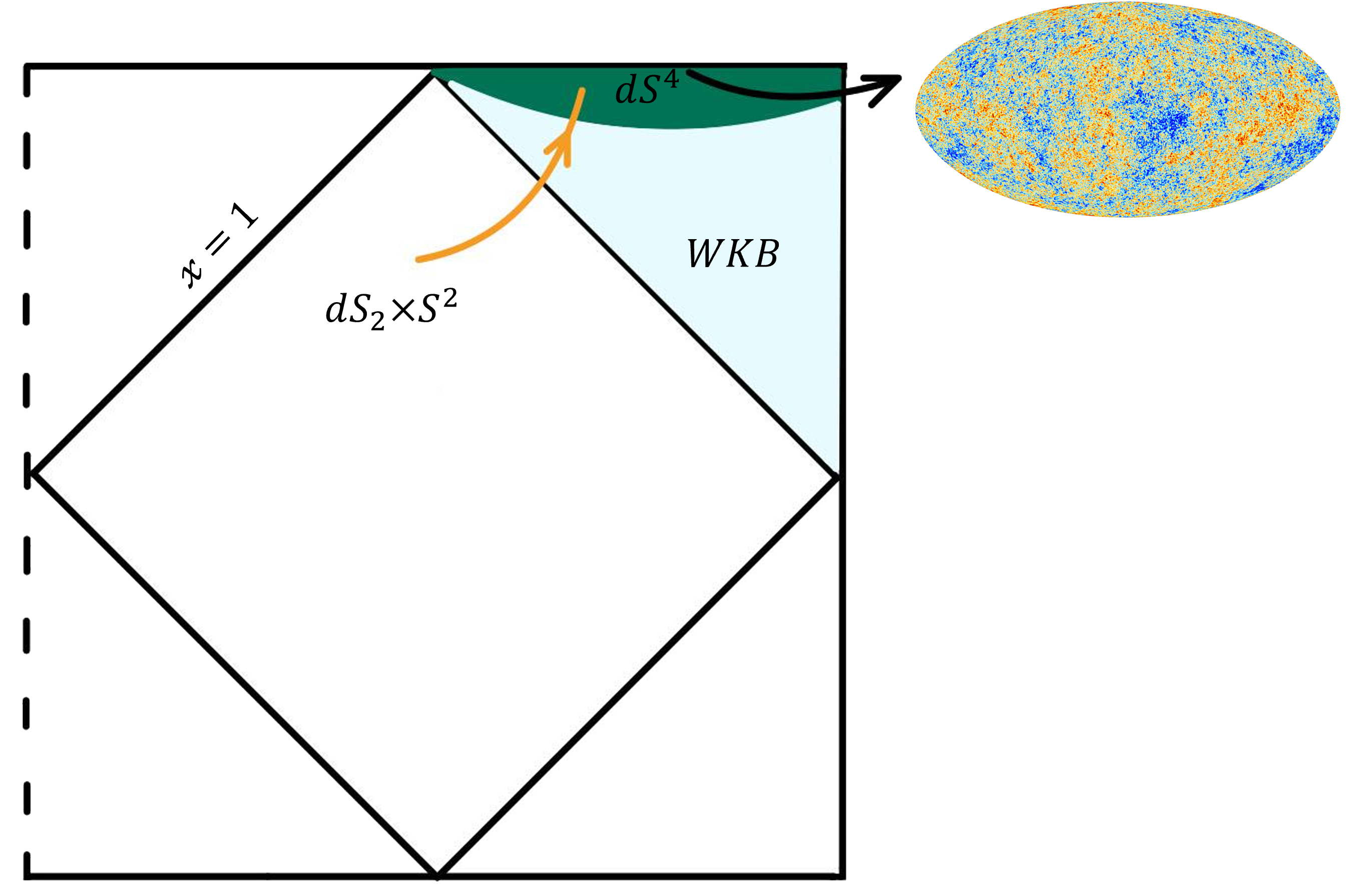}
   \caption{We show the three regimes of consideration. The WKB (blue) region ensures the proper continuation of solutions from $dS_2\times S^2$ all the way to asymptotic large-$r$ $dS_4$, where the signatures will be identified. Only half of the $dS_2\times S^2$ picture has been drawn. CMB map: ESA and the Planck Collaboration~\cite{ESA:PlanckCMB2013} }
   \label{fig:Regimes}
\end{figure}

The d-dimensional action for a free scalar field is given by
\begin{equation}
    \mathcal{S}=\int d^d x \sqrt{\text{det} g}\left(\frac{1}{2}g^{\mu\nu}\partial_{\mu}\phi\partial_{\nu}\phi - \frac{1}{2}m^2\phi^2\right)
\end{equation}
Extremising the action $\delta \mathcal{S}=0$ gives us the Klein Gordon for a free scalar field. We expand $\phi$ in spherical harmonics
\begin{equation}
    \phi=\sum s(r) Y^{lm}(\Omega)e^{-i\omega t}
\end{equation}
We solve the Klein Gordon equation for $\phi$,
\begin{equation}
(\Box+m^2)\phi=0
\end{equation}
Where $\Box=\frac{1}{\sqrt{-g}}\partial_\mu (\sqrt{-g}g^{\mu\nu} \partial_\nu)$
\\ \\
The most general blackening factor for an uncharged static black hole in de Sitter, the Schwarzschild de Sitter (SdS) black hole, is
\begin{equation}\label{Blackeningfactor}
    f(r)=-\frac{(r-r_c)(r-r_b)(r_b+r_c+r)}{rL^2}
\end{equation}
Inserting the spherical harmonics into the massless Klein Gordon equation gives us the general wave equation,
\begin{equation}
    \frac{1}{r^2}\partial_r(r^2f\partial_r s)+\frac{\omega^2}{f}s-\frac{l(l+1)}{r^2}s=0
\end{equation}
The wave equation can be solved straightforwardly in the large-$r$ $dS_4$ background and in the Nariai background with the appropriate blackening factors. However, to analytically extend the solution from the Nariai background to the large-$r$, we define an intermediate region. We call this the WKB region because we will be solving the wave equation with the WKB approximation. This gives us a better control on the regime of validity of the solutions, and allows us to define sufficient regions of overlap to analytically extend the solution across the horizon. We clarify these regions more in the following sections and  illustrate them in figure \ref{fig:Regimes} and Table~\ref{tab:regimes}.

\begin{table}[!ht]
  \centering
  \renewcommand{\arraystretch}{1.6}
  \begin{tabular}{@{}c l l l@{}}
    \toprule
    Regime & Geometry & Validity & Blackening factor \\
    \midrule
    1 & Nariai, $\mathrm{dS}_2\times S^2$
      & $(r-r_b)/r_b \ll 1$
      & $f(x) = 1-x^2$ \\
    2 & WKB
      & all $r$ (exact)
      & $f(r) = -\dfrac{(r-r_b)(r-r_c)(r+r_b+r_c)}{r L^2}$ \\
    3  & Asymptotic $\mathrm{dS}_4$
      & $(r-r_b)/r_b \gg 1$
      & $f(r) \simeq -r^2/L^2$ \\
    \bottomrule
  \end{tabular}
  \caption{Regimes of the Schwarzschild--de Sitter blackening factor. In regime 2 the blackening factor is exact; the approximation there
    is instead the WKB solution of the wave equation, valid at large
    frequency, $\omega_N\gg l(l+1)$, which overlaps regime 1 near the
    horizons and regime 3 at large $r$. Here $r_b$ and $r_c$ are the
    black-hole and cosmological horizons, and $L$ is the dS radius.}
  \label{tab:regimes}
\end{table}

\section{Scalar wave equation in Nariai}\label{sec:ScalarwaveequationinNariai}
We begin by solving for the scalar field in the $dS_2\times S^2$ background. The solution of this probe scalar field will then be extended across the regions defined in Figure~\ref{fig:Regimes}. After obtaining the (unnormalised) solution, we carefully normalise the solution in different regions. These regions are illustrated below,
\begin{figure}[H]
    \centering
    \includegraphics[width=0.7\linewidth]{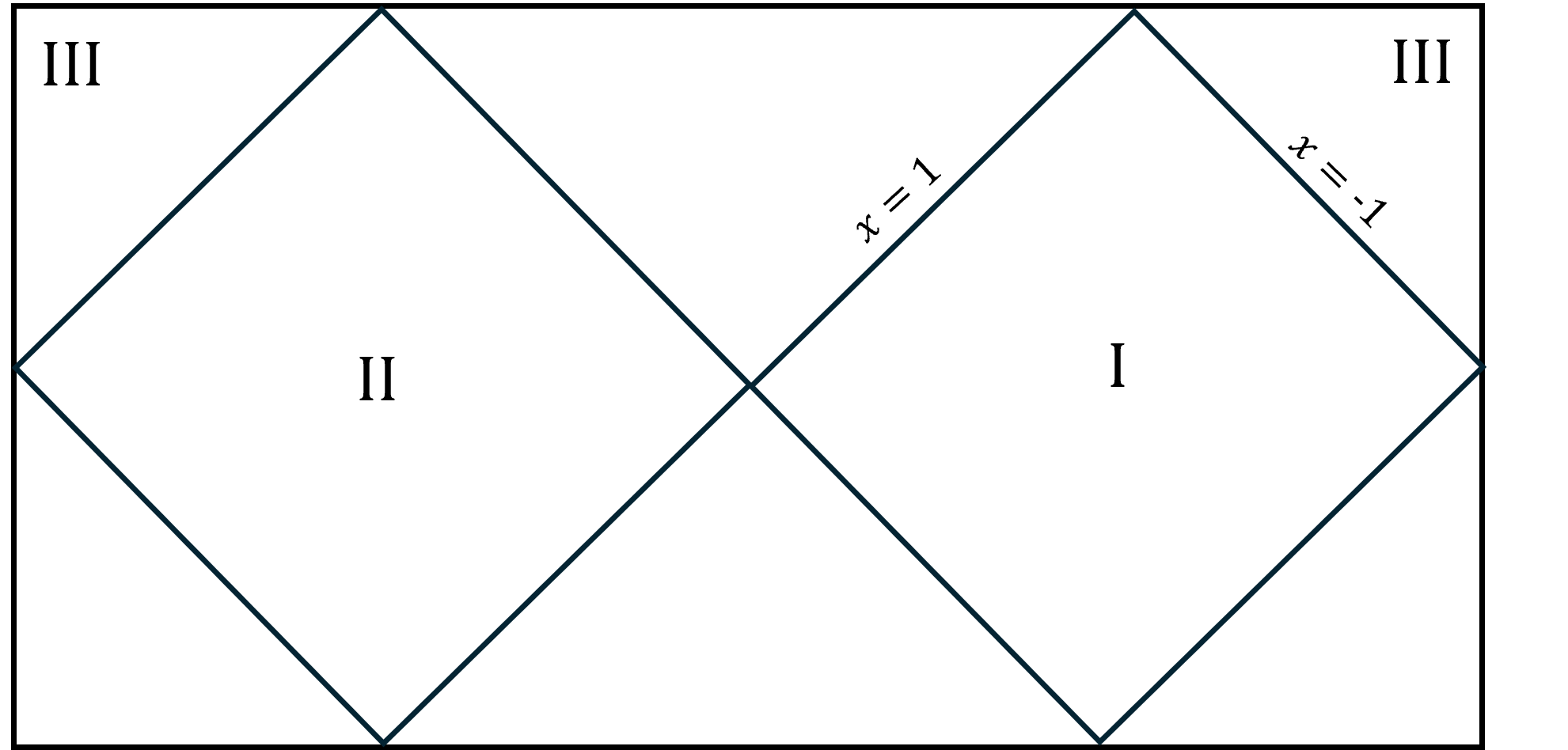}
    \caption{$dS_2\times S^2$ Penrose diagram, illustrating the different regions in which the modes are normalised in.}
    \label{fig:NariaiPenrose}
\end{figure}
Note that the regions in Figure~\ref{fig:NariaiPenrose} differ from those in Figure~\ref{fig:Regimes}. In essence, we solve the modes in $I$, define a global mode basis which combines $I+II$. The modes from $I+II$ then survive in $III$, where $r>r_c$. 
Expanding the scalar field in spherical harmonics, the Klein--Gordon equation reduces to
\begin{equation}
    -\partial_{\rho}\!\left[f(\rho)\partial_{\rho}s(\rho)\right]
    -\frac{\omega_N^2}{f(\rho)}s(\rho)
    +l(l+1)s(\rho)=0,
\end{equation}
where
\begin{equation}
    f(\rho)=\rho(1-\rho).
\end{equation}
Explicitly, the radial equation takes the form
\begin{equation}
\label{Nariaiwaveeqn}
    -\rho(1-\rho)s''(\rho)
    -(1-2\rho)s'(\rho)
    +l(l+1)s(\rho)
    -\frac{\omega_N^2}{\rho(1-\rho)}s(\rho)=0.
\end{equation}
This is an associated Legendre equation. Its general solution may therefore 
be written as
\begin{equation}
\label{NariaiSoln}
    s(\rho)
    =
    c_1 P_{\nu}^{2i\omega_N}(2\rho-1)
    +
    c_2 Q_{\nu}^{2i\omega_N}(2\rho-1),
\end{equation}
where
\begin{equation}
    \nu
    =
    \frac{1}{2}
    \left(
        \sqrt{1-4l(l+1)}-1
    \right).
\end{equation}
We shall work with the Legendre-$P$ branch, so that
\begin{equation}
\label{Nariaiconsider}
    s(\rho)
    =
    c_1 P_{\nu}^{2i\omega_N}(2\rho-1).
\end{equation}

\subsection{Coordinate and frequency conventions}

Before discussing the normalization of the modes, it is useful to clarify 
the different coordinate systems that will be employed. We distinguish 
three time coordinates,
\begin{equation}
    t_{\rm Sch},
    \qquad
    \tau_N,
    \qquad
    \tau,
\end{equation}
with corresponding frequencies
\begin{equation}
    \omega_t,
    \qquad
    \omega_N,
    \qquad
    \omega_\tau.
\end{equation}
Although the radial equation may be expressed naturally in terms of 
$\rho$ and $\tau_N$, the properly normalized modes will ultimately be 
written in terms of $\tau$. The corresponding radial solutions may be represented equivalently as
\begin{align}
    \phi_{\omega_N l}(\rho)
    &=
    \mathcal{C}
    P_{\nu}^{2i\omega_N}(2\rho-1),
    \\
    \phi_{\omega_\tau l}(x)
    &=
    \mathcal{C}_{\tau}
    P_{\nu}^{i\omega_\tau}(x),
    \\
    \phi_{\omega_\tau l}(y)
    &=
    \mathcal{C}_{\tau}
    P_{\nu}^{i\omega_\tau}(\tanh y).
\end{align}
The factors of two appearing in the order of the Legendre functions 
follow from the corresponding rescaling of the time coordinate.
\subsection{Klein--Gordon normalization}

We now determine the normalization of the scalar modes. The Klein--Gordon 
inner product between two solutions is
\begin{equation}
    (\phi_1,\phi_2)
    =
    i\int_{\Sigma}
    d\Sigma\,
    n^\mu
    \left(
        \bar{\phi}_1\partial_\mu\phi_2
        -
        \phi_2\partial_\mu\bar{\phi}_1
    \right),
\end{equation}
where $\Sigma$ denotes a Cauchy surface and $n^\mu$ is its future-directed 
unit normal.
After expanding the scalar field as
\begin{equation}
    \phi_{\omega lm}
    =
    s_{\omega l}(\rho)
    e^{-i\omega\tau}
    Y^{lm}(\theta,\varphi),
\end{equation}
the angular integration may be performed using the orthogonality of the 
spherical harmonics. The Klein--Gordon product consequently reduces to a 
radial normalization condition. The time derivative supplies the usual 
frequency-dependent factor, leading to an overall normalization 
proportional to
\begin{equation}
    \frac{1}{\sqrt{4\pi\omega}}.
\end{equation}
The remaining radial normalization can be determined efficiently by 
interpreting the radial equation as a one-dimensional scattering problem.

\subsection{Scattering description}\label{sec:4.3}

In the $y-$ coordinate, the scalar action takes the form
\begin{equation}
    \mathcal{S}
    =
    \frac{1}{2}
    \int d\tau\,dy\,
    \frac{1}{\cosh^2 y}
    \left[
        \cosh^2 y
        \left(
            \dot{\phi}^{\,2}
            -
            (\partial_y\phi)^2
        \right)
        -
        (\nabla_{\Omega_2}\phi)^2
    \right].
\end{equation}
Expanding in spherical harmonics and Fourier modes then gives
\begin{equation}
\label{NariaiSchrodinger}
    \left(
        -\partial_y^2
        +
        \frac{l(l+1)}{\cosh^2 y}
    \right)
    \phi_{\omega_\tau l}(y)
    =
    \omega_\tau^2
    \phi_{\omega_\tau l}(y).
\end{equation}
Thus, the radial Klein--Gordon problem is equivalent to a one-dimensional 
quantum-mechanical scattering problem with a P\"oschl--Teller potential,
\begin{equation}
    V(y)
    =
    \frac{l(l+1)}{\cosh^2 y}.
\end{equation}
The scattering normalization of the corresponding quantum-mechanical 
states therefore fixes the radial part of the Klein--Gordon normalization.
An unnormalized solution of \eqref{NariaiSchrodinger} is
\begin{equation}
    \phi_{\omega_\tau l}(y)
    =
    P_{\nu}^{i\omega_\tau}(\tanh y).
\end{equation}
In terms of $x=\tanh y$, this becomes
\begin{equation}
    \phi_{\omega_\tau l}(x)
    =
    \frac{1}{\Gamma(1-i\omega_\tau)}
    \left(
        \frac{1+x}{1-x}
    \right)^{i\omega_\tau/2}
    {}_2F_1
    \left(
        -\nu,\nu+1;
        1-i\omega_\tau;
        \frac{1-x}{2}
    \right).
\end{equation}
The two asymptotic regions $y\rightarrow\pm\infty$ correspond respectively 
to $x\rightarrow\pm1$. Near $x=1$,
\begin{equation}
    P_{\nu}^{i\omega_\tau}(x)
    \xrightarrow{x\rightarrow1}
    \frac{1}{\Gamma(1-i\omega_\tau)}
    \left(
        \frac{1+x}{1-x}
    \right)^{i\omega_\tau/2},
\end{equation}
whereas near $x=-1$,
\begin{align}
    P_{\nu}^{i\omega_\tau}(x)
    \xrightarrow{x\rightarrow-1}
    {}&
    -\frac{\sin(\pi\nu)\Gamma(i\omega_\tau)}{\pi}
    \left(
        \frac{1+x}{1-x}
    \right)^{-i\omega_\tau/2}
    \nonumber\\
    &+
    \frac{\Gamma(-i\omega_\tau)}
    {\Gamma(-\nu-i\omega_\tau)
     \Gamma(1+\nu-i\omega_\tau)}
    \left(
        \frac{1+x}{1-x}
    \right)^{i\omega_\tau/2}.
\end{align}
Since
\begin{equation}
    \frac{1+x}{1-x}
    =
    e^{2y},
\end{equation}
these asymptotic expressions become
\begin{equation}
    P_{\nu}^{i\omega_\tau}(\tanh y)
    \xrightarrow{y\rightarrow+\infty}
    \frac{1}{\Gamma(1-i\omega_\tau)}
    e^{i\omega_\tau y},
\end{equation}
and
\begin{align}
    P_{\nu}^{i\omega_\tau}(\tanh y)
    \xrightarrow{y\rightarrow-\infty}
    {}&
    -\frac{\sin(\pi\nu)\Gamma(i\omega_\tau)}{\pi}
    e^{-i\omega_\tau y}
    \nonumber\\
    &+
    \frac{\Gamma(-i\omega_\tau)}
    {\Gamma(-\nu-i\omega_\tau)
     \Gamma(1+\nu-i\omega_\tau)}
    e^{i\omega_\tau y}.
\end{align}
We choose the standard right-moving scattering convention
\begin{equation}
    \phi_R(y)
    \sim
    \begin{cases}
        e^{i\omega y}
        +
        R(\omega)e^{-i\omega y},
        & y\rightarrow-\infty,
        \\[2mm]
        T(\omega)e^{i\omega y},
        & y\rightarrow+\infty.
    \end{cases}
\end{equation}
The corresponding reflection and transmission amplitudes are
\begin{align}\label{eq:R&T}
    R(\omega_\tau)
    &=
    -\frac{
        \Gamma(-\nu-i\omega_\tau)
        \Gamma(1+\nu-i\omega_\tau)
        \sin(\pi\nu)
        \Gamma(i\omega_\tau)
    }{
        \pi\Gamma(-i\omega_\tau)
    },
    \\
    T(\omega_\tau)
    &=
    \frac{
        \Gamma(-\nu-i\omega_\tau)
        \Gamma(1+\nu-i\omega_\tau)
    }{
        \Gamma(1-i\omega_\tau)
        \Gamma(-i\omega_\tau)
    }.
\end{align}
With this convention, the scattering amplitudes satisfy
\begin{equation}
    |R(\omega_\tau)|^2+|T(\omega_\tau)|^2=1.
\end{equation}
It follows that the appropriately normalized radial solution in region $I$ 
may be written as
\begin{equation}
\label{NormalizedNariaiRadial}
    \phi_{\omega_\tau l}(x)
    =
    \frac{
        \Gamma(-\nu-i\omega_\tau)
        \Gamma(1+\nu-i\omega_\tau)
    }{
        \Gamma(-i\omega_\tau)
    }
    P_{\nu}^{i\omega_\tau}(x).
\end{equation}

\subsection{Global mode basis}

We now construct a basis of modes on the full Cauchy slice. For the first 
mode, the continuation between regions $I$ and $II$ gives,
\begin{equation}
v_{\omega,l}^{(1)}(x,\tau)
=
\begin{cases}
\displaystyle
\frac{1}{\sqrt{4\pi\omega}}
\frac{1}{\sqrt{1-e^{-2\pi\omega_\tau}}}
\frac{
\Gamma(-\nu-i\omega_\tau)
\Gamma(1+\nu-i\omega_\tau)
}{
\Gamma(-i\omega_\tau)
}
P_{\nu}^{i\omega_\tau}(x)
e^{-i\omega_\tau\tau}
Y^{lm},
& I,
\\[4mm]
\displaystyle
\frac{1}{\sqrt{4\pi\omega}}
\frac{1}{\sqrt{e^{2\pi\omega_\tau}-1}}
\frac{
\Gamma(-\nu-i\omega_\tau)
\Gamma(1+\nu-i\omega_\tau)
}{
\Gamma(-i\omega_\tau)
}
P_{\nu}^{i\omega_\tau}(x)
e^{-i\omega_\tau\tau}
Y^{lm},
& II.
\end{cases}
\end{equation}
The second independent mode is obtained by the replacement 
$x\rightarrow-x$,
\begin{equation}
v_{\omega,l}^{(2)}(x,\tau)
=
\begin{cases}
\displaystyle
\frac{1}{\sqrt{4\pi\omega}}
\frac{1}{\sqrt{1-e^{-2\pi\omega_\tau}}}
\frac{
\Gamma(-\nu-i\omega_\tau)
\Gamma(1+\nu-i\omega_\tau)
}{
\Gamma(-i\omega_\tau)
}
P_{\nu}^{i\omega_\tau}(-x)
e^{-i\omega_\tau\tau}
Y^{lm},
& I,
\\[4mm]
\displaystyle
\frac{1}{\sqrt{4\pi\omega}}
\frac{1}{\sqrt{e^{2\pi\omega_\tau}-1}}
\frac{
\Gamma(-\nu-i\omega_\tau)
\Gamma(1+\nu-i\omega_\tau)
}{
\Gamma(-i\omega_\tau)
}
P_{\nu}^{i\omega_\tau}(-x)
e^{-i\omega_\tau\tau}
Y^{lm},
& II.
\end{cases}
\end{equation}

The remaining two modes are obtained from the opposite-frequency branches.
These are positive frequency with respect to the future-directed time in
region $II$, so their roles in $I$ and $II$ are exchanged relative to
$v^{(1)}$ and $v^{(2)}$,
\begin{equation}
v_{\omega,l}^{(3)}(x,\tau)
=
\begin{cases}
\displaystyle
\frac{1}{\sqrt{4\pi\omega}}
\frac{1}{\sqrt{e^{2\pi\omega_\tau}-1}}
\overline{\frac{
\Gamma(-\nu-i\omega_\tau)
\Gamma(1+\nu-i\omega_\tau)
}{
\Gamma(-i\omega_\tau)
}}
P_{\nu}^{-i\omega_\tau}(x)
e^{i\omega_\tau\tau}
Y^{lm},
& I,
\\[4mm]
\displaystyle
\frac{1}{\sqrt{4\pi\omega}}
\frac{1}{\sqrt{1-e^{-2\pi\omega_\tau}}}
\overline{\frac{
\Gamma(-\nu-i\omega_\tau)
\Gamma(1+\nu-i\omega_\tau)
}{
\Gamma(-i\omega_\tau)
}}
P_{\nu}^{-i\omega_\tau}(x)
e^{i\omega_\tau\tau}
Y^{lm},
& II.
\end{cases}
\end{equation}
Similarly,
\begin{equation}
v_{\omega,l}^{(4)}(x,\tau)
=
\begin{cases}
\displaystyle
\frac{1}{\sqrt{4\pi\omega}}
\frac{1}{\sqrt{e^{2\pi\omega_\tau}-1}}
\overline{\frac{
\Gamma(-\nu-i\omega_\tau)
\Gamma(1+\nu-i\omega_\tau)
}{
\Gamma(-i\omega_\tau)
}}
P_{\nu}^{-i\omega_\tau}(-x)
e^{i\omega_\tau\tau}
Y^{lm},
& I,
\\[4mm]
\displaystyle
\frac{1}{\sqrt{4\pi\omega}}
\frac{1}{\sqrt{1-e^{-2\pi\omega_\tau}}}
\overline{\frac{
\Gamma(-\nu-i\omega_\tau)
\Gamma(1+\nu-i\omega_\tau)
}{
\Gamma(-i\omega_\tau)
}}
P_{\nu}^{-i\omega_\tau}(-x)
e^{i\omega_\tau\tau}
Y^{lm},
& II.
\end{cases}
\end{equation}
The modes in regions $I$ and $II$ are related by analytic continuation 
across the corresponding horizon. Together, the left- and right-moving 
solutions and their conjugate branches provide the mode basis required 
for constructing the scalar two-point function.
It remains to determine the continuation of these modes into region $III$. 
Since region $III$ is reached by crossing the horizon at $x=1$, it is 
convenient to replace the associated Legendre function by its 
hypergeometric representation,
\begin{equation}
\label{LegendreHypergeometric}
    P_{\nu}^{i\omega_\tau}(x)
    =
    \frac{1}{\Gamma(1-i\omega_\tau)}
    \left(
        \frac{1+x}{1-x}
    \right)^{i\omega_\tau/2}
    {}_2F_1
    \left(
        -\nu,\nu+1;
        1-i\omega_\tau;
        \frac{1-x}{2}
    \right).
\end{equation}
Unlike the Legendre representation, this form makes the relevant branch 
structure explicit and is therefore better suited to analytic continuation 
across $x=1$. We may then consequently continue each mode into region $III$ across the
horizon at $x=1$.
\subsection{Analytic continuation of the modes to region $III$}
\label{continuationIII}
We now determine the analytic continuation of the mode functions into
region $III$ and verify that the resulting solutions match the
corresponding modes in regions $I$ and $II$ near the horizons. For
notational convenience, throughout this subsection we write
\begin{equation}
    \omega \equiv \omega_\tau.
\end{equation}
We also collect the relevant formulae \cite{DLMF1},
\begin{align}
    &{}_2F_1(a,b;c;z)
    =
    \frac{\Gamma(c)\Gamma(c-a-b)}{\Gamma(c-a)\Gamma(c-b)}\,
    {}_2F_1(a,b;a+b-c+1;1-z)
    \nonumber\\
    &\quad+
    (1-z)^{c-a-b}\,
    \frac{\Gamma(c)\Gamma(a+b-c)}{\Gamma(a)\Gamma(b)}\,
    {}_2F_1(c-a,c-b;c-a-b+1;1-z),
    \label{eq:connection}
    \\
    &{}_2F_1(a,b;c;z)
    =
    (1-z)^{c-a-b}\,{}_2F_1(c-a,c-b;c;z),
    \label{eq:euler}
    \\
   & \Gamma(z)\Gamma(1-z)
    =
    \frac{\pi}{\sin(\pi z)},
    \label{eq:reflection}
\end{align}
and reference them throughout this subsection.

Before continuing to region $III$, we write the four modes in regions $I$
and $II$ using \eqref{LegendreHypergeometric}. For compactness, we define
\begin{align}
    \chi &=
    \frac{1}{\sqrt{4\pi\omega}}
    \frac{1}{\sqrt{1-e^{-2\pi\omega}}}
    \frac{\Gamma(-\nu-i\omega)\Gamma(1+\nu-i\omega)}{\Gamma(-i\omega)},
\\
    \Sigma
    &=
    \frac{\pi}{
        \sin(i\pi\omega)
        \Gamma(1+\nu-i\omega)
        \Gamma(-\nu-i\omega)
    },
    \\
    \Omega
    &=
    \frac{\pi}{
        \sin(i\pi\omega)
        \Gamma(-\nu)
        \Gamma(\nu+1)
    },
\end{align}
so that the thermal factor of region $II$ in $v_1,v_2$, and of region $I$
in $v_3,v_4$, appears as $e^{-\pi\omega}$. 
Then we have,
\begin{align}
    v_1
    ={}&
    \frac{\chi}{\Gamma(1-i\omega)}
    \left(\frac{1+x}{1-x}\right)^{i\omega/2}
    {}_2F_1\!\left(-\nu,\nu+1;1-i\omega;\tfrac{1-x}{2}\right)
    e^{-i\omega\tau}\,Y^{lm}
    \times
    \begin{cases}
        1, & I,\\
        e^{-\pi\omega}, & II,
    \end{cases}
    \label{eq:v1_hyp}
    \\
    v_2
    ={}&
    \chi\Bigg[
        -\frac{\Sigma}{\Gamma(1+i\omega)}
        \left(\frac{1-x}{1+x}\right)^{i\omega/2}
        {}_2F_1\!\left(-\nu,\nu+1;1+i\omega;\tfrac{1-x}{2}\right)
    \nonumber\\
    &\qquad
        +\frac{\Omega}{\Gamma(1-i\omega)}
        \left(\frac{1-x}{1+x}\right)^{-i\omega/2}
        {}_2F_1\!\left(-\nu,\nu+1;1-i\omega;\tfrac{1-x}{2}\right)
    \Bigg]
    e^{-i\omega\tau}\,Y^{lm}
    \times
    \begin{cases}
        1, & I,\\
        e^{-\pi\omega}, & II,
    \end{cases}
    \label{eq:v2_hyp}
    \\
    v_3
    ={}&
    \frac{\chi^{*}}{\Gamma(1+i\omega)}
    \left(\frac{1+x}{1-x}\right)^{-i\omega/2}
    \overline{{}_2F_1\!\left(-\nu,\nu+1;1-i\omega;\tfrac{1-x}{2}\right)}
    e^{i\omega\tau}\,\overline{Y^{lm}}
    \times
    \begin{cases}
        e^{-\pi\omega}, & I,\\
        1, & II,
    \end{cases}
    \label{eq:v3_hyp}
    \\
    v_4
    ={}&
    \chi^{*}\Bigg[
        -\frac{\Sigma^{*}}{\Gamma(1-i\omega)}
        \left(\frac{1-x}{1+x}\right)^{-i\omega/2}
        \overline{{}_2F_1\!\left(-\nu,\nu+1;1+i\omega;\tfrac{1-x}{2}\right)}
    \nonumber\\
    &\qquad
        +\frac{\Omega^{*}}{\Gamma(1+i\omega)}
        \left(\frac{1-x}{1+x}\right)^{i\omega/2}
        \overline{{}_2F_1\!\left(-\nu,\nu+1;1-i\omega;\tfrac{1-x}{2}\right)}
    \Bigg]
    e^{i\omega\tau}\,\overline{Y^{lm}}
    \times
    \begin{cases}
        e^{-\pi\omega}, & I,\\
        1, & II.
    \end{cases}
    \label{eq:v4_hyp}
\end{align}
In all four modes the argument of the hypergeometric function,
$\frac{1-x}{2}$, vanishes at the horizon $x=1$, so the modes continue
directly into region $III$. For $v_2$ and $v_4$ this form was obtained by
rewriting $P^{i\omega}_\nu(-x)$, whose hypergeometric argument
$\frac{1+x}{2}$ lies on the branch cut of ${}_2F_1$ for $x>1$, with the
connection formula \eqref{eq:connection}, Euler's transformation
\eqref{eq:euler} and the reflection formula \eqref{eq:reflection}.

\paragraph{Continuing $v_1$ and $v_3$:}
We begin by writing $v_1$ in region $III$. Near the horizon $x\rightarrow 1$, its
asymptotic behaviour in region $I$ is
\begin{equation}
    \left.v_1\right|_{I,\,x\rightarrow1}
    =
    \frac{
        \Gamma(-\nu-i\omega)
        \Gamma(1+\nu-i\omega)
    }{
        \Gamma(1-i\omega)
        \Gamma(-i\omega)
    }
    \left(
        \frac{2}{1-x}
    \right)^{i\omega/2}
    e^{-i\omega\tau}.
\end{equation}
The corresponding solution in region $II$ behaves as
\begin{equation}
    \left.v_1\right|_{II,\,x\rightarrow1}
    =
    \frac{
        \Gamma(-\nu-i\omega)
        \Gamma(1+\nu-i\omega)
    }{
        \Gamma(1-i\omega)
        \Gamma(-i\omega)
    }
    \left(
        \frac{2}{1-x}
    \right)^{i\omega/2}
    e^{-\pi\omega}
    e^{-i\omega\tau}.
\end{equation}
The continuation between regions $I$ and $III$ is determined by the
near-horizon relation
\begin{equation}
    \left.(1-x)e^{2\tau}\right|_{I}
    \to 
    \left.(x-1)e^{2\tau}\right|_{III}.
    \label{eq:nearhorizon}
\end{equation}
Therefore in region $III$ we obtain
\begin{equation}
    \left.v_1\right|_{III,\,x\rightarrow1}
    =
    \frac{
        \Gamma(-\nu-i\omega)
        \Gamma(1+\nu-i\omega)
    }{
        \Gamma(1-i\omega)
        \Gamma(-i\omega)
    }
    \left(
        \frac{2}{x-1}
    \right)^{i\omega/2}
    e^{-i\omega\tau}.
\end{equation}
It follows immediately that the asymptotic forms of $v_1$ in regions $I$ and $III$ coincide. On the other hand, in matching regions $II$ and $III$, the relevant branch vanishes in the corresponding near-horizon limit. Hence the continuation of $v_1$ into region $III$
is self-consistent. Since $v_3$ is obtained from the corresponding conjugate-frequency branch, its matching follows directly from the same near-horizon argument. Therefore, $v_1|_{III}$ and $v_3|_{III}$ are,
\begin{align}
    \left.v_1\right|_{III}
    ={}&
    \frac{\chi}{\Gamma(1-i\omega)}
    \left(\frac{x+1}{x-1}\right)^{i\omega/2}
    {}_2F_1\!\left(-\nu,\nu+1;1-i\omega;\tfrac{1-x}{2}\right)
    e^{-i\omega\tau}\,Y^{lm},
    \\
    \left.v_3\right|_{III}
    ={}&
    \frac{\chi^{*}e^{-\pi\omega}}{\Gamma(1+i\omega)}
    \left(\frac{x+1}{x-1}\right)^{-i\omega/2}
    \overline{{}_2F_1\!\left(-\nu,\nu+1;1-i\omega;\tfrac{1-x}{2}\right)}
    e^{+i\omega\tau}\,\overline{Y^{lm}}.
\end{align}

\paragraph{Continuing $v_2$ and $v_4$:}
Since every ${}_2F_1$ in \eqref{eq:v2_hyp} and \eqref{eq:v4_hyp} has
argument $\frac{1-x}{2}$, $v_2$ and $v_4$ are continued using the same near-horizon relation \eqref{eq:nearhorizon} as $v_1$. The difference is that $v_2$ and $v_4$ contain two branches, which are continued from different regions and carry the thermal weight of the region they come
from. In $v_2$, the $\Omega$ branch is continued from region $I$ and the $\Sigma$ branch from region $II$; in $v_4$ the roles are exchanged. We write out their form before the continuation, introducing $\alpha, \beta, \tilde \alpha$ and $\tilde \beta$.
\begin{align}
    \left.v_2\right|_{III}
    ={}&
    \chi\Bigg[
        -\frac{\alpha\,\Sigma}{\Gamma(1+i\omega)}
        \left(\frac{x-1}{x+1}\right)^{i\omega/2}
        {}_2F_1\!\left(-\nu,\nu+1;1+i\omega;\tfrac{1-x}{2}\right)
    \nonumber\\
    &\qquad
        +\frac{\beta\,\Omega}{\Gamma(1-i\omega)}
        \left(\frac{x-1}{x+1}\right)^{-i\omega/2}
        {}_2F_1\!\left(-\nu,\nu+1;1-i\omega;\tfrac{1-x}{2}\right)
    \Bigg]
    e^{-i\omega\tau}\,Y^{lm},
    \label{eq:v2III1}
    \\
    \left.v_4\right|_{III}
    ={}&
    \chi^{*}\Bigg[
        -\frac{\widetilde\alpha\,\Sigma^{*}}{\Gamma(1-i\omega)}
        \left(\frac{x-1}{x+1}\right)^{-i\omega/2}
        \overline{{}_2F_1\!\left(-\nu,\nu+1;1+i\omega;\tfrac{1-x}{2}\right)}
    \nonumber\\
    &\qquad
        +\frac{\widetilde\beta\,\Omega^{*}}{\Gamma(1+i\omega)}
        \left(\frac{x-1}{x+1}\right)^{i\omega/2}
        \overline{{}_2F_1\!\left(-\nu,\nu+1;1-i\omega;\tfrac{1-x}{2}\right)}
    \Bigg]
    e^{i\omega\tau}\,\overline{Y^{lm}}.
    \label{v4III1}
\end{align}
The constants $\alpha$, $\beta$ for $v_2$, and $\widetilde\alpha$, $\widetilde\beta$ for $v_4$, are therefore just the thermal weights,
\begin{equation}
    \alpha=e^{-\pi\omega},
    \qquad
    \beta=1,
    \qquad
    \widetilde\alpha=1,
    \qquad
    \widetilde\beta=e^{-\pi\omega}.
\end{equation}
Replacing $\frac{1-x}{1+x}\to\frac{x-1}{x+1}$ in each branch, the modes in
region $III$ are
\begin{align}
    \left.v_2\right|_{III}
    ={}&
    \chi\Bigg[
        -\frac{\alpha\,\Sigma}{\Gamma(1+i\omega)}
        \left(\frac{x-1}{x+1}\right)^{i\omega/2}
        {}_2F_1\!\left(-\nu,\nu+1;1+i\omega;\tfrac{1-x}{2}\right)
    \nonumber\\
    &\qquad
        +\frac{\beta\,\Omega}{\Gamma(1-i\omega)}
        \left(\frac{x-1}{x+1}\right)^{-i\omega/2}
        {}_2F_1\!\left(-\nu,\nu+1;1-i\omega;\tfrac{1-x}{2}\right)
    \Bigg]
    e^{-i\omega\tau}\,Y^{lm},
    \label{eq:v2III1}
    \\
    \left.v_4\right|_{III}
    ={}&
    \chi^{*}\Bigg[
        -\frac{\widetilde\alpha\,\Sigma^{*}}{\Gamma(1-i\omega)}
        \left(\frac{x-1}{x+1}\right)^{-i\omega/2}
        \overline{{}_2F_1\!\left(-\nu,\nu+1;1+i\omega;\tfrac{1-x}{2}\right)}
    \nonumber\\
    &\qquad
        +\frac{\widetilde\beta\,\Omega^{*}}{\Gamma(1+i\omega)}
        \left(\frac{x-1}{x+1}\right)^{i\omega/2}
        \overline{{}_2F_1\!\left(-\nu,\nu+1;1-i\omega;\tfrac{1-x}{2}\right)}
    \Bigg]
    e^{i\omega\tau}\,\overline{Y^{lm}}.
    \label{v4III1}
\end{align}

At large frequency, the two branches of each mode reduce to the
manifestly conjugate powers $\left(\frac{x-1}{x+1}\right)^{\pm i\omega/2}$.
Having fixed the continuation, we collect all our mode functions in the three regions in table~\ref{tab:modes}.
We are also interested in the behaviour of the modes at large frequency $\omega_\tau$. This is also presented in table~\ref{tab:modes_largeomega}. In this limit, the functions and prefactors drastically simplify. In this simplification we have used that the ${}_2F_1$ functions go to unity in this limit. To see this, let us rewrite the ${}_2F_1$,
\begin{equation*}
{}_2F_1\!\left(-\nu,\nu+1;1\pm i\omega;\tfrac{1-x}{2}\right)
\end{equation*}
The third argument is large. Writing out the hypergeometric series,
\begin{align}
    {}_2F_1\!\left(-\nu,\nu+1;1\pm i\omega;z\right)
    &=
    \sum_{n=0}^{\infty}
    \frac{(-\nu)_n\,(\nu+1)_n}{(1\pm i\omega)_n}\,
    \frac{z^n}{n!},
    \qquad
    z=\frac{1-x}{2}
    \\
    &=
    1+\frac{(-\nu)(\nu+1)}{1\pm i\omega}\,z+\dots\,\,\,,
    \nonumber
\end{align}
where $(a)_n$ is the Pochhammer symbol, we see that the denominator grows with $\omega$. For $\omega\gg n$,
\begin{equation}
    (1\pm i\omega)_n=\prod_{k=0}^{n-1}(1+k\pm i\omega)
    \simeq(\pm i\omega)^n,
\end{equation}
so the $n$-th term is suppressed by $\omega^{-n}$. The series therefore becomes
\begin{equation}
    {}_2F_1\!\left(-\nu,\nu+1;1\pm i\omega;\tfrac{1-x}{2}\right)
    =
    1
    \mp\frac{i\,l(l+1)}{\omega}\,\frac{1-x}{2}
    +\mathcal{O}\!\left(\frac{l^2(l+1)^2}{\omega^2}\right)
    \;\xrightarrow{\;\omega\gg l(l+1)\;}\;1 .
\end{equation}
 From table~\ref{tab:modes_largeomega}, we notice that at large frequencies, the dominant modes in region $III$ are $v_1$ and the branch of $v_4$ incident from region $II$. We will use this fact while computing the two point function in the cosmological region.
\begin{landscape}
\begin{table}[p]
\centering
\renewcommand{\arraystretch}{1.5}
\setlength{\tabcolsep}{5pt}
\caption{Mode functions in regions I, II and III (left), and their large-frequency limit (right). In the large-frequency column we keep, in each entry, only the leading behaviour at large $\omega$, dropping corrections of relative order $l(l+1)/\omega$ and $e^{-\pi\omega}$. In $v_2|_{III}$ both branches are of the same order, $e^{-\pi\omega}$, and are kept.}
\label{tab:modes}
\label{tab:modes_largeomega}
\begin{adjustbox}{max width=\linewidth, max totalheight=0.9\textheight}
\setlength{\aboverulesep}{0pt}
\setlength{\belowrulesep}{0pt}
\setlength{\extrarowheight}{3pt}
\begin{tabular}{@{}c c l|l@{}}
\toprule
\textbf{Mode} & \textbf{Region} & \textbf{Mode function} & \textbf{Large-frequency limit} \rule{0pt}{2.8ex}\\
\midrule
\multirow{3}{*}{$v_1$}
 & I   & $\chi\,P^{i\omega}_{\nu}(x)\,e^{-i\omega\tau}\,Y^{lm}$
       & $\displaystyle \frac{1}{\sqrt{4\pi\omega}}\left(\frac{1+x}{1-x}\right)^{i\omega/2}e^{-i\omega\tau}\,Y^{lm}$ \\
 & II  & $\chi\,e^{-\pi\omega}\,P^{i\omega}_{\nu}(x)\,e^{-i\omega\tau}\,Y^{lm}$
       & $\displaystyle \frac{1}{\sqrt{4\pi\omega}}\,e^{-\pi\omega}\left(\frac{1+x}{1-x}\right)^{i\omega/2}e^{-i\omega\tau}\,Y^{lm}$ \\
 & III & $\displaystyle \frac{\chi}{\Gamma(1-i\omega)}\left(\frac{x+1}{x-1}\right)^{i\omega/2}
          {}_2F_1\!\big({-\nu},\nu+1;1-i\omega;\tfrac{1-x}{2}\big)\,e^{-i\omega\tau}\,Y^{lm}$
       & $\displaystyle \frac{1}{\sqrt{4\pi\omega}}\left(\frac{x+1}{x-1}\right)^{i\omega/2}e^{-i\omega\tau}\,Y^{lm}$ \\[4pt]
\midrule
\multirow{3}{*}{$v_2$}
 & I   & $\chi\,P^{i\omega}_{\nu}(-x)\,e^{-i\omega\tau}\,Y^{lm}$
       & $\displaystyle \frac{1}{\sqrt{4\pi\omega}}\left(\frac{1-x}{1+x}\right)^{i\omega/2}e^{-i\omega\tau}\,Y^{lm}$ \\
 & II  & $\chi\,e^{-\pi\omega}\,P^{i\omega}_{\nu}(-x)\,e^{-i\omega\tau}\,Y^{lm}$
       & $\displaystyle \frac{1}{\sqrt{4\pi\omega}}\,e^{-\pi\omega}\left(\frac{1-x}{1+x}\right)^{i\omega/2}e^{-i\omega\tau}\,Y^{lm}$ \\
 & III & $\begin{aligned}[t]
          &\chi\,e^{-i\omega\tau}\,Y^{lm}\bigg[-\frac{e^{-\pi\omega}\,\Sigma}{\Gamma(1+i\omega)}
             \left(\frac{x-1}{x+1}\right)^{i\omega/2}
             {}_2F_1\!\big({-\nu},\nu+1;1+i\omega;\tfrac{1-x}{2}\big)\\
          &\qquad+\frac{\Omega}{\Gamma(1-i\omega)}
             \left(\frac{x-1}{x+1}\right)^{-i\omega/2}
             {}_2F_1\!\big({-\nu},\nu+1;1-i\omega;\tfrac{1-x}{2}\big)\bigg]
          \end{aligned}$
       & $\begin{aligned}[t]
          &\frac{1}{\sqrt{4\pi\omega}}\,e^{-\pi\omega}\bigg[\left(\frac{x-1}{x+1}\right)^{i\omega/2}\\
          &\qquad+2i\sin(\pi\nu)\left(\frac{x-1}{x+1}\right)^{-i\omega/2}\bigg]e^{-i\omega\tau}\,Y^{lm}
          \end{aligned}$ \\[4pt]
\midrule
\multirow{3}{*}{$v_3$}
 & I   & $\chi^{*}e^{-\pi\omega}\,P^{-i\omega}_{\bar\nu}(x)\,e^{i\omega\tau}\,\overline{Y^{lm}}$
       & $\displaystyle \frac{1}{\sqrt{4\pi\omega}}\,e^{-\pi\omega}\left(\frac{1+x}{1-x}\right)^{-i\omega/2}e^{i\omega\tau}\,\overline{Y^{lm}}$ \\
 & II  & $\chi^{*}\,P^{-i\omega}_{\bar\nu}(x)\,e^{i\omega\tau}\,\overline{Y^{lm}}$
       & $\displaystyle \frac{1}{\sqrt{4\pi\omega}}\left(\frac{1+x}{1-x}\right)^{-i\omega/2}e^{i\omega\tau}\,\overline{Y^{lm}}$ \\
 & III & $\displaystyle \frac{\chi^{*}e^{-\pi\omega}}{\Gamma(1+i\omega)}\left(\frac{x+1}{x-1}\right)^{-i\omega/2}
          \overline{{}_2F_1\!\big({-\nu},\nu+1;1-i\omega;\tfrac{1-x}{2}\big)}\,e^{i\omega\tau}\,\overline{Y^{lm}}$
       & $\displaystyle \frac{1}{\sqrt{4\pi\omega}}\,e^{-\pi\omega}\left(\frac{x+1}{x-1}\right)^{-i\omega/2}e^{i\omega\tau}\,\overline{Y^{lm}}$ \\[4pt]
\midrule
\multirow{3}{*}{$v_4$}
 & I   & $\chi^{*}e^{-\pi\omega}\,P^{-i\omega}_{\bar\nu}(-x)\,e^{i\omega\tau}\,\overline{Y^{lm}}$
       & $\displaystyle \frac{1}{\sqrt{4\pi\omega}}\,e^{-\pi\omega}\left(\frac{1-x}{1+x}\right)^{-i\omega/2}e^{i\omega\tau}\,\overline{Y^{lm}}$ \\
 & II  & $\chi^{*}\,P^{-i\omega}_{\bar\nu}(-x)\,e^{i\omega\tau}\,\overline{Y^{lm}}$
       & $\displaystyle \frac{1}{\sqrt{4\pi\omega}}\left(\frac{1-x}{1+x}\right)^{-i\omega/2}e^{i\omega\tau}\,\overline{Y^{lm}}$ \\
 & III & $\begin{aligned}[t]
          &\chi^{*}e^{i\omega\tau}\,\overline{Y^{lm}}\bigg[-\frac{\Sigma^{*}}{\Gamma(1-i\omega)}
             \left(\frac{x-1}{x+1}\right)^{-i\omega/2}
             \overline{{}_2F_1\!\big({-\nu},\nu+1;1+i\omega;\tfrac{1-x}{2}\big)}\\
          &\qquad+\frac{e^{-\pi\omega}\,\Omega^{*}}{\Gamma(1+i\omega)}
             \left(\frac{x-1}{x+1}\right)^{i\omega/2}
             \overline{{}_2F_1\!\big({-\nu},\nu+1;1-i\omega;\tfrac{1-x}{2}\big)}\bigg]
          \end{aligned}$
       & $\begin{aligned}[t]
          &\frac{1}{\sqrt{4\pi\omega}}\bigg[\left(\frac{x-1}{x+1}\right)^{-i\omega/2}\bigg]e^{i\omega\tau}\,\overline{Y^{lm}}
          \end{aligned}$ \\[4pt]
\bottomrule
\end{tabular}
\end{adjustbox}
\end{table}
\end{landscape}

\section{WKB region}\label{sec:WKBregion}

The WKB region provides an intermediate regime connecting the scalar-field solution in the near-Nariai geometry, $dS_2\times S^2$, to the large-$r$ $dS_4$ region. We begin from the Schwarzschild--de Sitter blackening function
\begin{equation}
    f(r)=-\frac{(r-r_b)(r-r_c)(r+r_b+r_c)}{rL^2},
\end{equation}
where the sign has been chosen so that $f(r)<0$ in the region through which the continuation to large $r$ is performed. The radial wave equation is
\begin{equation}
   -\frac{1}{r^2}\partial_r\!\left(r^2 f(r)\partial_r s\right)
   -\frac{\omega^2}{f(r)}s
   +\frac{l(l+1)}{r^2}s=0.
\end{equation}
After dividing by the coefficient of $s''$, this can be written in the standard form
\begin{equation}
    s''(r)+P(r)s'(r)+V(r)s(r)=0,
\end{equation}
with
\begin{equation}
    P(r)=\frac{2}{r}+\frac{f'(r)}{f(r)}.
\end{equation}
It is useful to remove the first-derivative term by defining
\begin{equation}
    u(r)=\exp\!\left[\frac12\int^r P(\tilde r)\,\dd\tilde r\right]s(r)
    =\sqrt{r(r-r_b)(r-r_c)(r+r_b+r_c)}\,s(r).
\end{equation}
The radial equation then becomes
\begin{equation}
    u''(r)+Q(r)u(r)=0,
    \qquad
    Q(r)=V(r)-\frac12P'(r)-\frac14P(r)^2.
\end{equation}
For the matching calculation we are interested in the high-frequency WKB regime. The leading part of the effective potential is
\begin{equation}\label{eq:Qsimp_polished}
Q(r)\simeq
\frac{r^3L^4\omega^2+l(l+1)L^2(r-r_b)(r-r_c)(r+r_b+r_c)}
{r(r-r_b)^2(r-r_c)^2(r+r_b+r_c)^2}.
\end{equation}
The omitted terms arise from $P'$ and $P^2$. They do not carry the leading $\omega^2$ term and are therefore subleading in the large-frequency overlap region. This is the first approximation that we use. In a classically allowed region, $Q(r)>0$, the two WKB branches are
\begin{equation}\label{eq:generalWKBsoln_polished}
    s_{\pm}(r)=
    \frac{1}{\sqrt{r(r-r_b)(r-r_c)(r+r_b+r_c)}}
    \frac{1}{Q(r)^{1/4}}
    \exp\!\left[\pm i\int^r\sqrt{Q(r')}\,\dd r'\right].
\end{equation}
The corresponding validity condition is
\begin{equation}\label{eq:WKBcondition_polished}
    \left|\frac{(\sqrt{Q})'}{Q}\right|\ll1.
\end{equation}
We shall choose the sign of the WKB branch separately in each overlap region so that its phase agrees with the exact solution to which it is being matched.

\subsection{Matching to the Nariai region}

To match to the Nariai solution we work between the two nearby horizons, with $r\approx r_b \approx r_c$. In addition to the WKB condition, we take the frequency term in \eqref{eq:Qsimp_polished} to dominate the angular-momentum term. Explicitly, the approximation requires 
\begin{equation}
    r^3L^4\omega^2
    \gg
    \left|l(l+1)L^2(r-r_b)(r-r_c)(r+r_b+r_c)\right|.
\end{equation}
This approximation is especially valid near the horizon. Under this assumption,
\begin{equation}\label{eq:SimplifiedQ_polished}
    Q(r)\simeq
    \frac{r^2L^4\omega^2}
    {(r-r_b)^2(r-r_c)^2(r+r_b+r_c)^2}.
\end{equation}
Because the matching region is close to the degenerate horizon, the slowly varying numerator may further be evaluated at $r=r_b$,
\begin{equation}
    Q(r)\simeq
    \frac{r_b^2L^4\omega^2}
    {(r-r_b)^2(r-r_c)^2(r+r_b+r_c)^2}.
\end{equation}
This replacement is not made in the factors that become singular at the horizons: those factors must retain their full $r$ dependence in order to reproduce the logarithmic near-horizon phase.
Defining
\begin{equation}
    I_{\rm WKB}^{(N)}(R)
    =\int_{r_0}^{R}\sqrt{Q(r)}\,\dd r,
\end{equation}
we obtain
\begin{align}
I_{\rm WKB}(R)|_{I}
={}&\frac{L^2r_b\omega}
{(r_b-r_c)(2r_b+r_c)(r_b+2r_c)}
\Bigg[
(r_b+2r_c)\log\!\left(\frac{R-r_b}{r_0-r_b}\right)
\nonumber\\
&\hspace{2.8cm}
-(2r_b+r_c)\log\!\left(\frac{R-r_c}{r_0-r_c}\right)
+(r_b-r_c)\log\!\left(\frac{R+r_b+r_c}{r_0+r_b+r_c}\right)
\Bigg].
\end{align}
The WKB prefactor simplifies in the same approximation to
\begin{equation}
    \frac{1}{\sqrt{r(r-r_b)(r-r_c)(r+r_b+r_c)}}\frac{1}{Q^{1/4}}
    \simeq \frac{1}{r_bL\sqrt{\omega}},
\end{equation}
where quantities that vary only slowly across the near-horizon overlap region have again been evaluated at $r\simeq r_b$.

We now take the near-degenerate limit $r_b\to r_c$. The third logarithm in the WKB phase is regular in this limit and contributes only an $R$-independent phase at the order relevant for matching; we absorb it, together with the corresponding $r_0$ dependence, into the overall coefficient. The singular horizon-dependent part becomes
\begin{equation}
    \left(
    \frac{(R-r_b)(r_0-r_c)}{(r_0-r_b)(R-r_c)}
    \right)^{\frac{iL^2\omega}{3(r_b-r_c)}}.
\end{equation}
The $r_0$-dependent factor is independent of the matching point $R$ and can likewise be absorbed into the normalization. Hence the radial dependence relevant for matching is
\begin{equation}\label{eq:NariaiWKB_polished}
    s(R)=c_\omega
    \left(\frac{R-r_b}{R-r_c}\right)^{\frac{iL^2\omega}{3(r_b-r_c)}}.
\end{equation}
Using the near-Nariai coordinate and frequency rescalings established previously, this exponent is equivalently written as
\begin{equation}
    s(r)=\widetilde c_\omega
    \left(\frac{r-r_b}{r_c-r}\right)^{i\omega_N}.
\end{equation}
The sign change between $R-r_c$ and $r_c-R$ amounts to a branch-dependent constant phase, which is again absorbed into $\widetilde c_\omega$.
This agrees with the large-frequency behavior of the Nariai mode,
\begin{equation}
    P_{\nu}^{2i\omega_N}(x)
    \sim
    \frac{1}{\Gamma(1-2i\omega_N)}
    \left(\frac{1+x}{1-x}\right)^{i\omega_N},
\end{equation}
with $x=(2r-r_b-r_c)/(r_c-r_b)$. Thus the WKB solution reproduces the required Nariai radial dependence in their common high-frequency, near-horizon overlap region.

\subsection{Matching to the large-$r$ $dS_4$ region}

We next continue the WKB solution toward large $r$. Here it is important not to use the near-Nariai simplification \eqref{eq:SimplifiedQ_polished}; instead we return to \eqref{eq:Qsimp_polished}, since the angular-momentum contribution combines with the frequency contribution in the large-$r$ asymptotics. One finds
\begin{equation}\label{eq:Qlarge_polished}
    \sqrt{Q(r)}|_{r\to\infty}
    =\frac{L\sqrt{l(l+1)+L^2\omega^2}}{r^2}
    +\mathcal{O}(r^{-3}).
\end{equation}
We therefore define
\begin{equation}
    \Delta_{\rm WKB}
    \equiv
    L\sqrt{l(l+1)+L^2\omega^2}.
\end{equation}

The phase integral contains a logarithmic divergence inherited from the cosmological horizon. Rather than allowing this horizon contribution to affect the large-$r$ phase used for matching, we separate the integral into a regulated, $R$-independent part and an explicitly integrable large-$r$ part through the following scheme,
\begin{align}
     I_{WKB|_{II}}=i\int_{r_0}^R
    \left(\underbrace{\sqrt{Q(r)}-\frac{| r_c|^2  \frac{L^2 \omega }{(r_c-r_b)(r_c+2 r_b)}}{(r-r_c)r^2}-\sqrt{Q(r)}|R\rightarrow\infty}_{I_{-}\, ,  \text{subtracted divergence, $\Psi(r_c,\omega,l)$}}+\right.
   \nonumber \\
    \left. \underbrace{\frac{| r_c|^2  \frac{L^2 \omega }{(r_c-r_b) (r_b+2 r_c)}}{(r-r_c)r^2}+\sqrt{Q(r)}|R\rightarrow\infty}_{I_{+}\,\text{add-on}}\right)dr 
\end{align}
Where in the $I_+$ piece, we used,
\begin{equation}\label{Qrc}
    \sqrt{Q(r)}|_{r\rightarrow r_c}=\frac{| r_c|  \frac{L^2 \omega }{(r_c-r_b) (r_b+2 r_c)}}{r-r_c}+\text{finite}
\end{equation}
More compactly,
\begin{equation}
    I_{\rm WKB}(R)|_{II}
    \equiv
    \Psi_{r_c,\omega,l}+I_+(R).
\end{equation}
Here $\Psi_{r_c,\omega,l}$ denotes the finite phase obtained after subtracting the singular near-$r_c$ contribution. Its precise value depends on the subtraction convention, but this does not affect the radial matching: all $R$-independent pieces may be absorbed into the phase of the matching coefficient. The part that controls the large-$R$ radial behavior follows from \eqref{eq:Qlarge_polished},
\begin{equation}\label{eq:Iplus_polished}
    I_+(R)=-\frac{\Delta_{\rm WKB}}{R}+\mathcal{O}(R^{-2}).
\end{equation}
Correspondingly,
\begin{equation}
    Q(R)^{1/4}\simeq\frac{\sqrt{\Delta_{\rm WKB}}}{R},
\end{equation}
and the WKB solution becomes
\begin{equation}\label{eq:WKBlarge_polished}
    s(R)|^{\rm WKB}_{dS_4}
    =\frac{\mathcal N}{R\sqrt{\Delta_{\rm WKB}}}
    e^{i\Psi_{r_c,\omega,l}}
    e^{-i\Delta_{\rm WKB}/R}
    +\mathcal{O}(R^{-2}).
\end{equation}
We have chosen the WKB branch with phase $e^{-i\Delta/R}$ because this is the branch that matches the exact large-$r$ solution below.
\section{Wave equation for large-$r$ $dS_4$}
We solve the wave equation with $f(r)\approx\frac{-r^2}{L^2}$. This is simply a large-$r$ approximation of the usual $dS_4$ blackening factor, $1-\frac{r^2}{L^2}$.
\begin{equation}
     \frac{1}{r^2}\partial_r(r^2f\partial_r s)+\frac{\omega^2}{f}s-\frac{l(l+1)}{r^2}s=0
\end{equation}
This becomes 

\begin{equation}
   \frac{r^2 s''(r)}{L^2}+\frac{4 r s'(r)}{L^2}+\frac{L^2 \omega ^2 s(r)}{r^2}+ \frac{l (l+1) s(r)}{r^2}=0
\end{equation}
We define
$
\Delta_{dS_4}\equiv L\sqrt{l(l+1)+L^2\omega^2}
$
 such that the solution takes the form,

\begin{equation}\label{larger}
s(r)|_{dS_4}=
c_1 e^{i\frac{\Delta_{dS_4}}{r}}\left(\frac{r-i\Delta_{dS_4}}{r}\right)
+
c_2\, e^{-i\frac{\Delta_{dS_4}}{r}}\left(\frac{r+i\Delta_{dS_4}}{r}\right)
\end{equation}
We have kept the solution general here, as in the following section, the continuation of the modes from Nariai through the WKB region will fix the constants appearing in \eqref{larger}.

\section{Matching across all regions}\label{sec:ContinuationofModes}
We have now solved the wave equation in the Nariai, WKB and large-$r$ $dS_4$ regions. In this section we match these solutions across their overlap regions. This fixes the normalisation of the large-$r$ modes, and we then write the full mode functions in that region.
\subsection{Normalisation across regions}
Before addressing the analytic continuation, we first ensure that the solutions in the different regimes are consistently normalised. The WKB region serves as an intermediate gluing region between the near-Nariai and asymptotically $dS_4$ geometries. We have already verified that the solutions agree in their overlapping domains. For convenience, we collect the (unnormalised) radial solutions below:

\begin{align}
s(r)\big|_{dS_4}
&=
c_1 e^{i\Delta_{dS_4}/r}
\left(\frac{r-i\Delta_{dS_4}}{r}\right)
+
c_2 e^{-i\Delta_{dS_4}/r}
\left(\frac{r+i\Delta_{dS_4}}{r}\right),
\label{modecompare1}
\\
s(R)\big|^{\rm WKB}_{dS_4}
&=
\frac{\mathcal{N}}{R\sqrt{\Delta_{\rm WKB}}}
e^{i\left(\Psi_{r_c,\omega_t,l}+I_+\right)},
\label{modecompare2}
\\
s(R)\big|^{\rm WKB}_{\rm Nariai}
&=
\frac{\mathcal{N}}{r_b L\sqrt{\omega_t}}
\left(
\frac{R-r_b}{R-r_c}
\right)^{
\frac{iL^2\omega_t}{3(r_b-r_c)}
},
\label{modecompare3}
\\
s(x)\big|_{\rm Nariai}
&=
\frac{\chi}{\Gamma(1-2i\omega_N)}
\left(
\frac{x+1}{x-1}
\right)^{i\omega_N}.
\label{modecompare4}
\end{align}
Here, $\omega_t$ denotes the frequency conjugate to Schwarzschild time $t$, whereas $\omega_N$ denotes the dimensionless frequency conjugate to Nariai time $\tau_N$. The two time coordinates are related by
\begin{equation}
\tau_N
=
\frac{r_c-r_b}{r_b^2}\,t
=
\frac{\epsilon}{r_b}\,t,
\qquad
\epsilon
=
\frac{r_c-r_b}{r_b}.
\label{time_conversion}
\end{equation}
Requiring the time-dependent phases to agree,
\begin{equation}
e^{-i\omega_N\tau_N}
=
e^{-i\omega_t t},
\end{equation}
gives
\begin{equation}
\omega_N
=
\frac{r_b}{\epsilon}\,\omega_t
=
\frac{r_b^2}{r_c-r_b}\,\omega_t
.
\label{omega_conversion}
\end{equation}
The $dS_4$ quantity $\Delta_{dS_4}$ is defined in terms of the Schwarzschild frequency,
\begin{equation}
\Delta_{dS_4}
=
L\sqrt{l(l+1)+L^2\omega_t^2},
\qquad
[\Delta_{dS_4}]
=
[\Delta_{\rm WKB}]
=
\mathrm{length}.
\end{equation}
In \eqref{modecompare4}, we have suppressed the hypergeometric function because in the region under consideration it is trivial. In \eqref{modecompare1}, we have absorbed $\Delta_{\rm WKB}$ into the constants. To transform between \eqref{modecompare3} and \eqref{modecompare4}, we use
\begin{equation}
x
=
\frac{2r-r_b-r_c}{r_c-r_b}.
\end{equation}
To fix the relative normalisation, we compare the asymptotic $dS_4$ solution with the WKB solution in their common overlap region. We define
\begin{equation}
\Delta
\equiv
\Delta_{dS_4}
=
\Delta_{\rm WKB}.
\end{equation}
Since all $r$-independent contributions to the WKB phase have been absorbed into $\Psi_{r_c,\omega_t,l}$, the large-$r$ behaviour of $I_+$ is
\begin{equation}
I_+
=
-\frac{\Delta}{r}
+
\mathcal{O}(r^{-2}).
\end{equation}
Therefore,
\begin{equation}
s(r)\big|^{\rm WKB}_{dS_4}
=
\frac{\mathcal{N}}{r\sqrt{\Delta}}
e^{i\Psi_{r_c,\omega_t,l}}
e^{-i\Delta/r}
+
\mathcal{O}(r^{-2}).
\end{equation}
The asymptotic $dS_4$ solution is
\begin{equation}
s_{dS_4}(r)
=
c_1
\left(
\frac{r-i\Delta}{r}
\right)
e^{i\Delta/r}
+
c_2
\left(
\frac{r+i\Delta}{r}
\right)
e^{-i\Delta/r}.
\end{equation}
Since the WKB solution contains the phase $e^{-i\Delta/r}$, it matches the second branch of the $dS_4$ solution. Hence,
\begin{equation}
c_1=0.
\end{equation}
In the overlap region
\begin{equation}
r_b,r_c\ll r\ll\Delta,
\end{equation}
we have
\begin{equation}
\frac{r+i\Delta}{r}
=
1+\frac{i\Delta}{r}
\simeq
\frac{i\Delta}{r}.
\end{equation}
Thus,
\begin{equation}
s_{dS_4}(r)
\simeq
c_2
\frac{i\Delta}{r}
e^{-i\Delta/r}.
\end{equation}
Matching the prefactors gives
\begin{equation}
c_2\,i\Delta
=
\frac{\mathcal{N}}{\sqrt{\Delta}}
e^{i\Psi_{r_c,\omega_t,l}},
\end{equation}
and therefore
\begin{equation}
c_2
=
-\frac{i\mathcal{N}}{\Delta^{3/2}}
e^{i\Psi_{r_c,\omega_t,l}}
\end{equation}
The amplitude $\mathcal{N}$ is fixed by the near-horizon limit of the WKB
solution. Restoring units, a unit-amplitude Nariai branch normalised with respect
to $\omega_t$ is $\frac{1}{r_b\sqrt{4\pi\omega_t}}\,e^{\mp i\omega_t r_*}$; the
Jacobian $d\omega_\tau/d\omega_t=2r_b/\epsilon$ from the change of frequency
cancels between the mode and the $\delta$-function. Comparing with
\eqref{modecompare3}, $\mathcal{N}/(r_bL\sqrt{\omega_t})=1/(r_b\sqrt{4\pi\omega_t})$,
so that
\begin{equation}
\mathcal{N}
=
\frac{L}{2\sqrt{\pi}},
\end{equation}
we obtain
\begin{equation}\label{c2}
c_2
=
-\frac{iL}{2\sqrt{\pi}\,\Delta^{3/2}}
e^{i\Psi_{r_c,\omega_t,l}}
.
\end{equation}
Here $c_2$ fixes the large-$r$ continuation of a unit-amplitude branch in
region $III$.Here $c_2$ fixes the large-$r$ continuation of a unit-amplitude branch in region $III$, namely the branch whose WKB phase is $e^{-i\Delta/r}$, which continues to
\begin{equation}
    c_2\left(1+\frac{i\Delta}{r}\right)e^{-i\Delta/r}.
\end{equation}
The amplitudes and thermal weights inherited from the Nariai continuation multiply it. Since the radial equation is real, the complex-conjugate branch continues to
$\bar c_2\left(1-\frac{i\Delta}{r}\right)e^{i\Delta/r}$.
\subsection{Full modes in large-$r$ limit}
Now we can write the mode functions corresponding to the large-$r$ solutions. The $v_1(r,t)$ mode can be viewed as the continuation of $v_1(x)|_{III}$ in Table~\ref{tab:modes}. The Schwarzschild-time dependence is governed by $\omega_t$, whereas the thermal factors inherited from the Nariai continuation are governed by $\omega_N$. Including the Klein--Gordon normalisation, the first mode is
\begin{equation}
\begin{aligned}
v_1(r,t)
={}&
-\frac{T_N}{\sqrt{1-e^{-4\pi\omega_N}}}
\frac{iL}{2\sqrt{\pi}\,\Delta_{dS_4}^{3/2}}
e^{i\Psi_{r_c,\omega_t,l}}
\\
&\times
\left(
1+\frac{i\Delta_{dS_4}}{r}
\right)
e^{-i\Delta_{dS_4}/r}
e^{-i\omega_t t}.
\end{aligned}
\label{v1_ds4}
\end{equation}
Similarly, the third mode is
\begin{equation}
\begin{aligned}
v_3(r,t)
={}&
\frac{\overline{T_N}}{\sqrt{e^{4\pi\omega_N}-1}}
\frac{iL}{2\sqrt{\pi}\,\Delta_{dS_4}^{3/2}}
e^{-i\Psi_{r_c,\omega_t,l}}
\\
&\times
\left(
1-\frac{i\Delta_{dS_4}}{r}
\right)
e^{i\Delta_{dS_4}/r}
e^{i\omega_t t}.
\end{aligned}
\label{v3_ds4}
\end{equation}
Notice that $v_3^*$ is not exactly equal to $v_1$, since the thermal normalisation factors differ. In particular,
\begin{equation}
\frac{1}{\sqrt{1-e^{-4\pi\omega_N}}}
=
\frac{e^{2\pi\omega_N}}
{\sqrt{e^{4\pi\omega_N}-1}}.
\end{equation}
For $v_2$, the continuation of the Nariai mode $v_2(x)|_{III}$ gives two branches. We define
\begin{equation}
\begin{gathered}
R_N
\equiv
R(2\omega_N)
=
-\frac{\Gamma(-\nu-2i\omega_N)\Gamma(1+\nu-2i\omega_N)\sin(\pi\nu)\Gamma(2i\omega_N)}
{\pi\,\Gamma(-2i\omega_N)},
\\
T_N
\equiv
T(2\omega_N)
=
\frac{\Gamma(-\nu-2i\omega_N)\Gamma(1+\nu-2i\omega_N)}
{\Gamma(1-2i\omega_N)\Gamma(-2i\omega_N)},
\end{gathered}
\label{alpha_N_def}
\end{equation}
the transmission and reflection amplitudes of Section~\ref{sec:4.3} evaluated at
$\omega_\tau=2\omega_N$. The branch of $v_2$ continued from region $I$
has amplitude $R_N$, and the branch continued from region $II$ has
amplitude $e^{-2\pi\omega_N}$; these are the coefficients $\beta$ and
$\alpha$ of Section~\ref{continuationIII}, combined with $\chi\Omega$ and
$\chi\Sigma$.
Using \eqref{omega_conversion}, the coefficient $R_N$ can be written in terms of the Schwarzschild frequency as
\begin{equation}
R_N
=
-\frac{
\Gamma\left(-\nu-2i\frac{r_b}{\epsilon}\omega_t\right)
\Gamma\left(1+\nu-2i\frac{r_b}{\epsilon}\omega_t\right)
\sin(\pi\nu)\,
\Gamma\left(2i\frac{r_b}{\epsilon}\omega_t\right)
}{
\pi\,\Gamma\left(-2i\frac{r_b}{\epsilon}\omega_t\right)
}.
\label{alpha_schw}
\end{equation}
The second mode is therefore
\begin{align}
v_2(r,t)
={}&
\frac{1}{\sqrt{1-e^{-4\pi\omega_N}}}
\frac{L}{2\sqrt{\pi}\,\Delta_{dS_4}^{3/2}}
\Bigg[
-iR_N
e^{i\Psi_{r_c,\omega_t,l}}
\left(
1+\frac{i\Delta_{dS_4}}{r}
\right)
e^{-i\Delta_{dS_4}/r}
\nonumber\\
&\hspace{25mm}
+i\,e^{-2\pi\omega_N}
e^{-i\Psi_{r_c,\omega_t,l}}
\left(
1-\frac{i\Delta_{dS_4}}{r}
\right)
e^{i\Delta_{dS_4}/r}
\Bigg]
e^{-i\omega_t t}.
\label{v2_ds4}
\end{align}
The two branches arise from the full WKB solution, which contains the two complex-conjugate WKB exponentials.
Similarly, the fourth mode is
\begin{align}
v_4(r,t)
={}&
\frac{1}{\sqrt{1-e^{-4\pi\omega_N}}}
\frac{L}{2\sqrt{\pi}\,\Delta_{dS_4}^{3/2}}
\Bigg[
+i\,e^{-2\pi\omega_N}\,\overline{R_N}
e^{-i\Psi_{r_c,\omega_t,l}}
\left(
1-\frac{i\Delta_{dS_4}}{r}
\right)
e^{i\Delta_{dS_4}/r}
\nonumber\\
&\hspace{25mm}
-i
e^{i\Psi_{r_c,\omega_t,l}}
\left(
1+\frac{i\Delta_{dS_4}}{r}
\right)
e^{-i\Delta_{dS_4}/r}
\Bigg]
e^{i\omega_t t}.
\label{v4_ds4}
\end{align}
For real $\omega_N$,
\begin{equation}
|R_N|^2
=
\frac{\sin^2(\pi\nu)}{\sinh^2(2\pi\omega_N)+\sin^2(\pi\nu)},
\end{equation}
with $|R_N|^2+|T_N|^2=1$.
Equivalently, in terms of the Schwarzschild frequency,
\begin{equation}
|R_N|^2
=
\frac{\sin^2(\pi\nu)}{\sinh^2\!\left(2\pi\frac{r_b}{\epsilon}\omega_t\right)+\sin^2(\pi\nu)}.
\end{equation}
Thus, the quantities inherited from the $dS_4$ solution depend on the Schwarzschild frequency,
\begin{equation}
\Delta_{dS_4}
=
L\sqrt{l(l+1)+L^2\omega_t^2},
\qquad
\Psi
=
\Psi_{r_c,\omega_t,l},
\qquad
e^{\mp i\omega_t t},
\end{equation}
whereas the thermal and Gamma-function factors inherited from the Nariai continuation depend on
\begin{equation}
\omega_N
=
\frac{r_b}{\epsilon}\omega_t
=
\frac{r_b^2}{r_c-r_b}\omega_t
\end{equation}
through $\omega_\tau=2\omega_N$. For $\omega_N\gg l(l+1)$, $|T_N|\to1$ and
$|R_N|\sim e^{-2\pi\omega_N}$, so only $v_1$ and the branch of $v_4$ incident from region $II$
are unsuppressed at large $r$.

\section{Verifying the two-point function}
\label{sec:verifying2point}

In this section we check the mode functions against a known result. In regions I and II the geometry is
exactly $dS_2\times S^2$, so at fixed angular momentum $l$ the field behaves as a scalar on $dS_2$ with mass
\begin{equation}
    m^2=l(l+1)
\end{equation}
(in units of the $S^2$ radius). The immediate check is therefore to match the $dS_2$ correlator. This is a known result, and we recollect it here. The two-point function of a field of mass $m$ in the Euclidean vacuum of
$dS_2$ (unit radius) is \cite{ANNINOS_2012}
\begin{equation}
\langle\phi(x)\phi(y)\rangle_{dS_2}=\frac{\Gamma(h_{+})\Gamma(h_{-})}{4\pi}\,{}_{2}F_{1}\left(h_{+},h_{-};1;\frac{1+Z(x,y)}{2}\right),
\qquad
h_{\pm}=\frac{1}{2} \pm \frac{i}{2} \sqrt{4m^2-1} .
\end{equation}
In the $dS_2$ sector the $S^2$ harmonic gives $m^2=l(l+1)$, so that $h_+=-\nu$, $h_-=1+\nu$ and
$\tfrac12\sqrt{4m^2-1}=\kappa$. When $x,y$ are antipodal, $Z=-1$ and ${}_2F_1(h_+,h_-;1;0)=1$, so
\begin{equation}
\langle\phi(x)\phi(y)\rangle_{dS_2}\Big|_{Z=-1}=\frac{\Gamma(h_{+})\Gamma(h_{-})}{4\pi} .
\end{equation}
We notice that
\begin{equation}
    \Gamma(h_+)\Gamma(h_-)=|\Gamma(\tfrac12+i\kappa)|^2=\frac{\pi}{\cosh(\pi\kappa)} ,
\end{equation}
so that
\begin{equation}
\langle\phi(x)\phi(y)\rangle_{dS_2}\Big|_{Z=-1}=\frac{1}{4\cosh(\pi\kappa)} ,
\end{equation}
This is exactly what we reproduce. We denote our two point function with $G_l$,
\begin{equation}\label{approxresult8}
    G_l\big|_{\rm antipodal}=\frac{1}{2\pi\cosh(\pi\kappa)}\cdot\frac{\pi}{2}=\frac{1}{4\cosh(\pi\kappa)} .
\end{equation}
 For each $l$, $G_l$ is the $dS_2$ two-point function of a field
of mass $m^2=l(l+1)$, and the full correlator is
$\langle\phi\phi\rangle=\sum_l\frac{2l+1}{4\pi}P_l(\cos\theta)\,G_l$. Therefore we are able to reproduce standard $dS_2$ results. We provide details of the full computation in Appendix~\ref{dS2check}.
\section{Two-point function in the large-$r$ regime}\label{sec:2pntCMBregime}
In this section, we compute the two-point function in the regime where the corrections can be isolated. We first set up the full computation before making approximations that make the corrections manifest. We set the radius equal, and in this region, the radial coordinate is timelike. Therefore we set $r_1=r_2\equiv r$ and $t_1\neq t_2$.
We define the shorthand notation to avoid clutter throughout this section,
\begin{equation}
    \Delta t\equiv t_1-t_2,
    \qquad
    \Delta\equiv\Delta_{dS_4},
    \qquad
    \Psi\equiv\Psi_{r_c,\omega_t,l}.
\end{equation}
The Schwarzschild and Nariai frequencies are related by
\begin{equation}
    \omega_N
    =
    \frac{r_b}{\epsilon}\omega_t
    =
    \frac{r_b^2}{r_c-r_b}\omega_t,
    \qquad
    \epsilon
    =
    \frac{r_c-r_b}{r_b}.
\end{equation}
The coefficients inherited from the Nariai continuation are the
transmission and reflection amplitudes evaluated at $\omega_\tau=2\omega_N$,
\begin{equation}
    T_N=T(2\omega_N),
    \qquad
    R_N=R(2\omega_N),
    \qquad
    |T_N|^2+|R_N|^2=1,
\end{equation}
defined in \eqref{alpha_N_def}.
At equal radius, the radial difference phases vanish, whereas the phases involving the sum of the inverse radii remain,
\begin{equation}
    \exp\left[
    \pm i\Delta
    \left(
    \frac{1}{r_1}-\frac{1}{r_2}
    \right)
    \right]
    \longrightarrow 1, \quad   \exp\left[
    \pm i\Delta
    \left(
    \frac{1}{r_1}+\frac{1}{r_2}
    \right)
    \right]
    \longrightarrow
    e^{\pm 2i\Delta/r}.
\end{equation}
Furthermore,
\begin{equation}
    \left(1+\frac{i\Delta}{r}\right)
    \left(1-\frac{i\Delta}{r}\right)
    =
    1+\frac{\Delta^2}{r^2}.
\end{equation}
The first mode therefore gives
\begin{equation}
\begin{aligned}
v_1(r,t_1)v_1^*(r,t_2)
={}&
\frac{|T_N|^2}{1-e^{-4\pi\omega_N}}
\frac{L^2}{4\pi\Delta^3}
\left(1+\frac{\Delta^2}{r^2}\right)
e^{-i\omega_t\Delta t}.
\end{aligned}
\label{eq:v1_equal_r}
\end{equation}
For the second mode, we obtain
\begin{align}
v_2(r,t_1)v_2^*(r,t_2)
={}&
\frac{1}{1-e^{-4\pi\omega_N}}
\frac{L^2}{4\pi\Delta^3}
e^{-i\omega_t\Delta t}
\Bigg[
\left(|R_N|^2+e^{-4\pi\omega_N}\right)
\left(1+\frac{\Delta^2}{r^2}\right)
\nonumber\\
&\qquad
-
e^{-2\pi\omega_N}
R_N\,
e^{2i\Psi}
\left(1+\frac{i\Delta}{r}\right)^2
e^{-2i\Delta/r}
\nonumber\\
&\qquad
-
e^{-2\pi\omega_N}
\overline{R_N}\,
e^{-2i\Psi}
\left(1-\frac{i\Delta}{r}\right)^2
e^{+2i\Delta/r}
\Bigg].
\label{eq:v2_equal_r}
\end{align}
Since the last two terms are complex conjugates of one another, it is
useful to define
\begin{equation}
    \mathcal{R}(r,\omega_t,\omega_N,l)
    \equiv
    \operatorname{Re}
    \left[
    R_N\,
    e^{2i\Psi_{r_c,\omega_t,l}}
    \left(1+\frac{i\Delta}{r}\right)^2
    e^{-2i\Delta/r}
    \right].
\label{eq:R_definition}
\end{equation}
Then
\begin{equation}
\begin{aligned}
v_2(r,t_1)v_2^*(r,t_2)
={}&
\frac{1}{1-e^{-4\pi\omega_N}}
\frac{L^2}{4\pi\Delta^3}
e^{-i\omega_t\Delta t}
\\
&\times
\left[
\left(|R_N|^2+e^{-4\pi\omega_N}\right)
\left(1+\frac{\Delta^2}{r^2}\right)
-
2e^{-2\pi\omega_N}
\mathcal{R}(r,\omega_t,\omega_N,l)
\right].
\end{aligned}
\end{equation}
The third mode gives
\begin{equation}
\begin{aligned}
v_3(r,t_1)v_3^*(r,t_2)
={}&
\frac{|T_N|^2}{e^{4\pi\omega_N}-1}
\frac{L^2}{4\pi\Delta^3}
\left(1+\frac{\Delta^2}{r^2}\right)
e^{+i\omega_t\Delta t}.
\end{aligned}
\label{eq:v3_equal_r}
\end{equation}
Similarly, for the fourth mode,
\begin{align}
v_4(r,t_1)v_4^*(r,t_2)
={}&
\frac{1}{1-e^{-4\pi\omega_N}}
\frac{L^2}{4\pi\Delta^3}
e^{+i\omega_t\Delta t}
\Bigg[
\left(1+e^{-4\pi\omega_N}|R_N|^2\right)
\left(1+\frac{\Delta^2}{r^2}\right)
\nonumber\\
&\qquad
-
e^{-2\pi\omega_N}
R_N\,
e^{2i\Psi}
\left(1+\frac{i\Delta}{r}\right)^2
e^{-2i\Delta/r}
\nonumber\\
&\qquad
-
e^{-2\pi\omega_N}
\overline{R_N}\,
e^{-2i\Psi}
\left(1-\frac{i\Delta}{r}\right)^2
e^{+2i\Delta/r}
\Bigg].
\end{align}
Using \eqref{eq:R_definition}, this becomes
\begin{equation}
\begin{aligned}
v_4(r,t_1)v_4^*(r,t_2)
={}&
\frac{1}{1-e^{-4\pi\omega_N}}
\frac{L^2}{4\pi\Delta^3}
e^{+i\omega_t\Delta t}
\\
&\times
\left[
\left(1+e^{-4\pi\omega_N}|R_N|^2\right)
\left(1+\frac{\Delta^2}{r^2}\right)
-
2e^{-2\pi\omega_N}
\mathcal{R}(r,\omega_t,\omega_N,l)
\right].
\end{aligned}
\end{equation}
We can now combine all four contributions. Using $|T_N|^2+|R_N|^2=1$,
the coefficients of $e^{-i\omega_t\Delta t}$ and $e^{+i\omega_t\Delta t}$
are identical,
\begin{equation}
\begin{aligned}
&G^{(lm)}(r;t_1,t_2)
={}
\int_0^\infty d\omega_t\,
\frac{L^2}{4\pi\Delta^3}
\frac{1}{1-e^{-4\pi\omega_N}}
\Bigg\{
\\
&
e^{-i\omega_t\Delta t}
\left[
\left(1+e^{-4\pi\omega_N}\right)
\left(1+\frac{\Delta^2}{r^2}\right)
-
2e^{-2\pi\omega_N}
\mathcal{R}(r,\omega_t,\omega_N,l)
\right]
\\
&+
e^{+i\omega_t\Delta t}
\left[
\left(1+e^{-4\pi\omega_N}\right)
\left(1+\frac{\Delta^2}{r^2}\right)
-
2e^{-2\pi\omega_N}
\mathcal{R}(r,\omega_t,\omega_N,l)
\right]
\Bigg\},
\end{aligned}
\label{eq:equal_r_unequal_time}
\end{equation}
or, more compactly,
\begin{equation}
G^{(lm)}(r;t_1,t_2)
=
\int_0^\infty d\omega_t
\frac{L^2}{2\pi\Delta^3}
\cos(\omega_t\Delta t)
\left[
\coth(2\pi\omega_N)
\left(1+\frac{\Delta^2}{r^2}\right)
-
\frac{\mathcal{R}(r,\omega_t,\omega_N,l)}{\sinh(2\pi\omega_N)}
\right],
\label{eq:equal_r_compact}
\end{equation}
where throughout the integrand we use,
\begin{equation}
    \omega_N
    =
    \frac{r_b}{\epsilon}\omega_t
    =
    \frac{r_b^2}{r_c-r_b}\omega_t, \quad
\text{and}
\quad 
    \Delta
    =
    L\sqrt{l(l+1)+L^2\omega_t^2}.
\end{equation}
The correlator is even in $\Delta t$. This is required, since at large
$r$ the coordinate $t$ is spacelike, so points at equal $r$ are spacelike
separated and the commutator must vanish.

\subsection{Late-time limit}

We now take the late-time limit, $r\rightarrow\infty$, while keeping the
Schwarzschild-time separation $\Delta t=t_1-t_2$ fixed. In this limit,
\begin{equation}
    1+\frac{\Delta^2}{r^2}
    \longrightarrow 1,
    \qquad
    \left(1+\frac{i\Delta}{r}\right)^2
    \longrightarrow 1,
    \qquad
    e^{-2i\Delta/r}
    \longrightarrow 1.
\end{equation}
Consequently, the interference term reduces to
\begin{equation}
    \mathcal{R}_{\infty}(\omega_t,\omega_N,l)
    =
    \operatorname{Re}
    \left[
    R_N\,
    e^{2i\Psi_{r_c,\omega_t,l}}
    \right].
\label{eq:R_infinity}
\end{equation}
Putting everything together, we obtain
\begin{equation}
\begin{aligned}
G_{\mathrm{late}}^{(lm)}(t_1,t_2)
={}&
\int_0^\infty d\omega_t\,
\frac{L^2}{4\pi\Delta^3}
\frac{1}{1-e^{-4\pi\omega_N}}
\Bigg\{
\\
&
e^{-i\omega_t(t_1-t_2)}
\left[
1+e^{-4\pi\omega_N}
-
2e^{-2\pi\omega_N}
\mathcal{R}_{\infty}(\omega_t,\omega_N,l)
\right]
\\
&+
e^{+i\omega_t(t_1-t_2)}
\left[
1+e^{-4\pi\omega_N}
-
2e^{-2\pi\omega_N}
\mathcal{R}_{\infty}(\omega_t,\omega_N,l)
\right]
\Bigg\}
\\
={}&
\int_0^\infty d\omega_t\,
\frac{L^2}{2\pi\Delta^3}
\cos\big(\omega_t(t_1-t_2)\big)
\left[
\coth(2\pi\omega_N)
-
\frac{\mathcal{R}_{\infty}(\omega_t,\omega_N,l)}{\sinh(2\pi\omega_N)}
\right],
\end{aligned}
\label{eq:late_time_unequal_time}
\end{equation}
where
\begin{equation}
    \omega_N
    =
    \frac{r_b}{\epsilon}\omega_t
    =
    \frac{r_b^2}{r_c-r_b}\omega_t.
\end{equation}
Let us now keep the $\epsilon$ dependence explicit and rewrite \eqref{eq:R_infinity} and \eqref{eq:late_time_unequal_time},
\begin{equation}
\mathcal{R}_{\infty}(\omega_t,\epsilon,l)
=
\operatorname{Re}
\left[
R\!\left(2\tfrac{r_b}{\epsilon}\omega_t\right)
e^{2i\Psi_{r_c,\omega_t,l}}
\right],
\label{eq:R_infinity_epsilon}
\end{equation}
with $R\!\left(2\tfrac{r_b}{\epsilon}\omega_t\right)$ given in \eqref{alpha_schw}, and
\begin{equation}
G_{\mathrm{late}}^{(lm)}(t_1,t_2)
=
\int_0^\infty d\omega_t\,
\frac{L^2}{2\pi\Delta^3}
\cos\big(\omega_t(t_1-t_2)\big)
\left[
\coth\!\left(2\pi\tfrac{r_b}{\epsilon}\omega_t\right)
-
\frac{\mathcal{R}_{\infty}(\omega_t,\epsilon,l)}{\sinh\!\left(2\pi\tfrac{r_b}{\epsilon}\omega_t\right)}
\right].
\label{eq:late_time_epsilon}
\end{equation}
The sum over spherical harmonics in \eqref{eq:late_time_epsilon} is
performed in the following section. The remaining dependence on $\epsilon$
is removed by taking $\epsilon\to0$. This is the Nariai limit itself, while finite $\epsilon$ describes a near-Nariai
Schwarzschild--de Sitter geometry. At fixed $\omega_t$ it also sends $\omega_N=r_b\omega_t/\epsilon\to\infty$, the regime in which the near-horizon WKB matching of Section~\ref{sec:WKBregion} and the large-frequency form of the Nariai modes are valid. Since the angular sum extends to $l\sim k_\perp L$, this requires $r_b k_\parallel/\epsilon\gg(k_\perp L)^2$, which holds for any fixed $\mathbf{k}$ as $\epsilon\to0$. We take the limit at fixed $\omega_t$, before performing the angular sum. Although this limit loses information about the Nariai state, the
resulting correlator still differs from the standard $dS_4$ correlator in the static-patch slicing.
In this limit the two-point function reduces to
\begin{equation}\label{eq:epsilonzero}
G^{(lm)}(r;t_1,t_2)
=
\int_0^\infty d\omega_t\,
\frac{L^2}{2\pi\Delta^3}
\cos(\omega_t\Delta t)
\left(1+\frac{\Delta^2}{r^2}\right)
.
\end{equation}
Note that \eqref{eq:late_time_epsilon} has contributions from all the modes $v_1$ through $v_4$. We can simplify this further by noticing which modes have support in the cosmological region. This is seen explicitly in Table~\ref{tab:modes_largeomega}. At large Nariai frequency, we have that $v_1$ and the branch of $v_4$ incident from region $II$ remain unsuppressed. We employ this simplification in the following section. 
\\

\section{Isolating observational signatures}\label{sec:isolatingobservationalsignatures}

In this section we proceed with isolating the observational signatures of the Nariai saddle. This is done with the assumption that if inflation lasted longer than the minimum required, these signatures may emerge at late times. We look out for different signatures: those that are isotropic and more importantly, those that break isotropy. Within these corrections, we separate the corrections coming from the inflaton, and those coming from the effect of the $dS_2\times S^2$ metric. We thus interpret our two point function as the $dS_4$ two point function plus subleading effects that come from the fluctuations of the inflaton.
\subsection{Corrections from the Inflaton}
To identify the deviations from the standard de Sitter prediction, we compare the two-point function obtained from the Nariai initial conditions with that of a massless scalar field in the Bunch–Davies vacuum on $dS_4$. The latter is conventionally evaluated in the spatially flat slicing of de Sitter space and provides the reference correlator for primordial scalar fluctuations in inflationary cosmology. We first recall this well-known result \cite{Bunch:1978yq,Mukhanov:1990me}, 
\begin{equation}
    G_{\mathrm{dS}}
(\eta_1,\eta_2;\mathbf{x}_1,\mathbf{x}_2)
=
\frac{1}{2L^2}
\int
\frac{d^3\mathbf{k}}{(2\pi)^3}
\frac{1}{k^3}
(1+ik\eta_1)(1-ik\eta_2)
e^{-ik(\eta_1-\eta_2)}
e^{i\mathbf{k}\cdot(\mathbf{x}_1-\mathbf{x}_2)}
\end{equation}
before comparing it with our two-point function.
 We concluded that in the large-$r$ region, the leading contributions to the two-point function arise from the modes $v_1$ and $v_4$ previously defined in \eqref{v1_ds4} and \eqref{v4_ds4}. Their combined contribution is,
\begin{align}
    v_1(t_1)\,\overline{v_1(t_2)}+v_4(t_1)\,\overline{v_4(t_2)}
&=\frac{1}{1-e^{-4\pi\omega_N}}\frac{L^2}{4\pi\Delta^3}\left(1+\frac{\Delta^2}{r^2}\right)\nonumber
\\&\quad\times\left(|T_N|^2e^{-i\omega_t\Delta t}+e^{+i\omega_t\Delta t}\right)\nonumber
\\&\simeq\frac{L^2}{2\pi\Delta^3}\left(1+\frac{\Delta^2}{r^2}\right)\cos(\omega_t\Delta t),
\end{align}
 where we have taken the branch of $v_4$ incident from region $II$, and in the last line used
$|T_N|^2=1-|R_N|^2$ and $\omega_N\gg l(l+1)$, dropping terms of order
$e^{-4\pi\omega_N}$. In this limit
$\coth(2\pi\omega_N)\to1$ and
$\mathcal{R}/\sinh(2\pi\omega_N)\to0$. 
Then the two point function with the contribution of $v_1$ and $v_4$ at large $\omega_N$ is
\begin{equation}\label{eq:largeomegav1v42point}
     G^{(lm)}(r;t_1,t_2)=\int_0^\infty d\omega_t   \frac{L^2}{2\pi\Delta^3}\left(1+\frac{\Delta^2}{r^2}\right)\cos(\omega_t\Delta t )
\end{equation}
Symmetrising the integral we get,
\begin{equation}
     G^{(lm)}(r;t_1,t_2)=\frac{1}{2}\int_{-\infty}^\infty d\omega_t   \frac{L^2}{2\pi\Delta^3}\left(1+\frac{\Delta^2}{r^2}\right)\cos(\omega_t\Delta t )\label{symm2pt}
\end{equation}
Having obtained the symmetrized correlator, we now express it
in a form suitable for comparison with the standard de Sitter
result. The latter is written as an integral over three-dimensional momenta, $\int d^3k$, whereas our expression is decomposed into spherical harmonics and involves $\sum_{lm}\int d\omega_t$.
To establish a common integration measure, we first perform
the sum over $m$ using the spherical harmonic addition theorem,
which introduces the Legendre polynomial $P_l(\cos\theta)$.

\begin{equation}
 G^{(l)}(r;t_1,t_2)=\sum_{l=0}^{\infty}\frac{2l+1}{4\pi}P_{l}(\cos \theta)\int_0^\infty d\omega_t    \frac{L^2}{2\pi\Delta^3}\left(1+\frac{\Delta^2}{r^2}\right)\cos(\omega_t\Delta t )
\end{equation}
Now we take the small angle limit, and also large angular momentum $l$. Hilb's asymptotic formula gives,
\begin{equation}
    P_{l}(\cos \theta)=\sqrt\frac{\theta}{\sin{\theta}}\,J_0[(l+1/2)\theta]=\sqrt\frac{2}{\pi l\sin\theta}\cos[(l+1/2)\theta-\pi/4].
\end{equation}
Before we continue, we make some identifications. We define the physical transverse separation $\varrho=L\theta$, and the transverse momentum $k_{\perp}=\frac{l+1/2}{L}$. These definitions are derived in Appendix~\ref{app:coordtransform}. Then,
\begin{equation}
    \frac{2l+1}{4\pi}dl=\frac{L^2}{2\pi} k_{\perp} d k_{\perp}
\end{equation}
Then the full two point function becomes,
\begin{equation}
    G=\frac{1}{2}\int_{-\infty}^\infty d\omega_t \int_0^\infty d k_\perp \, k_\perp J_0(k_\perp \varrho) \frac{L^2}{2\pi\Delta^3}\left(1+\frac{\Delta^2}{r^2}\right)\cos(\omega_t\Delta t )
\end{equation}
Using the two-dimensional Fourier representation of $J_0$,
\begin{equation}
\int\frac{d^2k_\perp}{(2\pi)^2}\,e^{i\mathbf{k}_\perp\cdot\boldsymbol{\varrho}}\,f(k_\perp)
=\frac{1}{2\pi}\int_0^\infty dk_\perp\,k_\perp\,J_0(k_\perp\varrho)\,f(k_\perp),
\end{equation}
which follows from $\int_0^{2\pi}d\phi\,e^{ix\cos\phi}=2\pi J_0(x)$, the two-point function becomes
\begin{equation}
    G=\frac{1}{2}\frac{L^4}{2\pi}\int_{-\infty}^\infty d\omega_t\int\frac{d^2k_\perp}{(2\pi)^2}\,\frac{1}{\Delta^3}\left(1+\frac{\Delta^2}{r^2}\right)\cos(\omega_t\Delta t)e^{i\mathbf{k}_\perp\cdot\boldsymbol{\varrho}}
\end{equation}
Which we then write as,
\begin{equation}
  G  =\frac{L^4}{2}\int\frac{d^3\mathbf{k}}{(2\pi)^3}\,\frac{1}{\Delta^3}\left(1+\frac{\Delta^2}{r^2}\right)\cos(\omega_t\Delta t)e^{i\mathbf{k}_\perp\cdot\boldsymbol{\varrho}}
\end{equation}
Making sure all the variables are consistent for the comparison,
\begin{align}
   G_{N\to dS}(\eta; \mathbf{x}_1,\mathbf{x_2})&=\frac{L^4}{2}\int\frac{d^3\mathbf{k}}{(2\pi)^3}\,\frac{1}{\Delta^3}\left(1+\frac{\Delta^2}{r^2}\right)
    \cos\!\left(k_\parallel\,\Delta x_\parallel\right)\,e^{i\mathbf{k}_\perp\cdot\Delta\mathbf{x}_\perp}
    \\&=\frac{L^4}{2}\int\frac{d^3\mathbf{k}}{(2\pi)^3}\,\frac{1}{\Delta^3}\left(1+\frac{\Delta^2}{r^2}\right)
    e^{i\mathbf{k}\cdot\Delta\mathbf{x}},
\end{align}
with
\begin{equation}
    x_\parallel=t,\quad \Delta x_\parallel=t_1-t_2,\quad k_\parallel=\omega_t,\quad
    \Delta\mathbf{x}_\perp=\boldsymbol{\varrho},\quad
    \mathbf{k}=(k_\parallel,\mathbf{k}_\perp),\quad d^3\mathbf{k}=dk_\parallel\,d^2k_\perp,
\end{equation}
\begin{equation}
    \Delta=L\sqrt{l(l+1)+L^2k_\parallel^2}=L^2\sqrt{k_\parallel^2+k_\perp^2-\frac{1}{4L^2}} .
\end{equation}
At leading order in $(kL)^{-2}$, where $\Delta\simeq L^2k$ and
$\Delta^2/r^2\simeq k^2\eta^2$, this is exactly comparable to
\begin{align}
G_{\mathrm{dS}}
(\eta;\mathbf{x}_1,\mathbf{x}_2)
=
\frac{1}{2L^2}
\int
\frac{d^3\mathbf{k}}{(2\pi)^3}
\frac{1+k^2\eta^2}{k^3}
e^{i\mathbf{k}\cdot(\mathbf{x}_1-\mathbf{x}_2)}
\label{eq:dS_flat_slicing_equal_time}
\end{align}

\subsection{Subleading effects}
The subleading effects can be captured by going to the next order in Hilb's formula,
\begin{equation}
    P_l(\cos\theta)=\sqrt{\frac{\theta}{\sin\theta}}
    \left[J_0\big((l+\tfrac12)\theta\big)-\frac{1-\theta\cot\theta}{8(l+\tfrac12)\theta}\,J_1\big((l+\tfrac12)\theta\big)\right]
    \left[1+\mathcal{O}\!\left((l+\tfrac12)^{-2}\right)\right].
\end{equation}
Expanding for small $\theta$, we get,
\begin{align}
    \sqrt{\frac{\theta}{\sin\theta}}&\simeq1+\frac{\theta^2}{12}+...
    \\
    \frac{1}{\theta}-\cot\theta&\simeq \frac{\theta}{3}+...
\end{align}
Using the previous definitions $\theta=\varrho/L,k_\perp=\frac{l+1/2}{L}$, we rewrite Hilb's formula,
\begin{equation}
    P_l(\cos\left(\varrho/L\right))\simeq\left(1+\frac{\varrho^2}{12L^2}\right)J_0[k_\perp\varrho]-\left(\frac{\varrho}{24L^2k_\perp}\right)J_1[k_\perp \varrho]+...
\end{equation}
The $J_1$-function can also be represented as a fourier integral by setting $n=1$ in the general identity,
\begin{equation}
    J_{n}\left(z\right)=\frac{1}{\pi}\int_{0}^{\pi}\cos\left(z\sin\theta-n\theta
\right)\,\mathrm{d}\theta=\frac{i^{-n}}{\pi}\int_{0}^{\pi}e^{iz\cos\theta}\cos
\left(n\theta\right)\,\mathrm{d}\theta.
\end{equation}
For $n=1$ this gives
$\int_0^{2\pi}d\varphi\,\cos\varphi\,e^{iz\cos\varphi}=2\pi i\,J_1(z)$.
Writing $\varphi$ for the angle between $\mathbf{k}_\perp$ and
$\boldsymbol{\varrho}$, so that
$\mathbf{k}_\perp\cdot\boldsymbol{\varrho}=k_\perp\varrho\cos\varphi$, the
$J_1$ term becomes an angular average over the direction of
$\mathbf{k}_\perp$,
\begin{equation}
    -\frac{\varrho}{24L^2k_\perp}J_1(k_\perp\varrho)
    =
    \int_0^{2\pi}\frac{d\varphi}{2\pi}\,
    \frac{i\,\mathbf{k}_\perp\cdot\boldsymbol{\varrho}}{24L^2k_\perp^2}\,
    e^{i\mathbf{k}_\perp\cdot\boldsymbol{\varrho}},
\end{equation}
in the same way as
$J_0(k_\perp\varrho)=\int_0^{2\pi}\frac{d\varphi}{2\pi}\,e^{i\mathbf{k}_\perp\cdot\boldsymbol{\varrho}}$
for the leading term. Since $\boldsymbol{\varrho}$ is transverse,
$\mathbf{k}_\perp\cdot\boldsymbol{\varrho}=\mathbf{k}\cdot\boldsymbol{\varrho}$.
Using this, with $\Delta\simeq L^2k$ at leading order, we assemble the two-point function to subleading order,
\begin{equation}
    G_{\text{sub}}=\frac{1}{2L^2}\int \frac{d^3\mathbf{k}}{(2\pi)^3}\frac{1+k^2\eta^2}{k^3}\left(1+\frac{\varrho^2}{12L^2}+\frac{i \mathbf{k}\cdot \boldsymbol{\varrho}}{24L^2k_{\perp}^2}\right)
    e^{i\mathbf{k}\cdot\Delta\mathbf{x}}
\end{equation}
The subleading corrections can be expressed as derivatives
with respect to the transverse momenta. Using
\begin{equation}
    x_\perp^i e^{i\mathbf{k}_\perp\cdot\mathbf{x}_\perp}
    =
    -i\frac{\partial}{\partial k_\perp^i}
    e^{i\mathbf{k}_\perp\cdot\mathbf{x}_\perp},
\end{equation}
we integrate by parts to transfer the momentum derivatives
from the Fourier exponential to the remaining integrand.
The boundary terms vanish and we obtain,
\begin{equation}
\begin{aligned}
    G_{\rm sub}
    =\frac{1}{2L^2}
    \int\frac{d^3\mathbf{k}}{(2\pi)^3}\,
    e^{i\mathbf{k}\cdot\Delta\mathbf{x}}
    \bigg[
    F
    -\frac{1}{12L^2}\nabla_{k_\perp}^2F
    -\frac{1}{24L^2}
    \boldsymbol{\nabla}_{k_\perp}\cdot
    \left(\frac{\mathbf{k}_\perp}{k_\perp^2}F\right)
    \bigg],
\end{aligned}
\end{equation}
where
\begin{equation}
    F=\frac{1+k^2\eta^2}{k^3},
    \qquad
    k^2=k_\parallel^2+k_\perp^2,
    \qquad
    \mu=\frac{k_\parallel}{k}.
\end{equation}
Evaluating the transverse derivatives gives the
Hilb corrections,
\begin{equation}
    -\frac{1}{12L^2}\nabla_{k_\perp}^2F
    -\frac{1}{24L^2}\boldsymbol{\nabla}_{k_\perp}\cdot
    \left(\frac{\mathbf{k}_\perp}{k_\perp^2}F\right)
    =
    -\frac{1}{12L^2}
    \left[
    \frac{15}{2}\frac{1-2\mu^2}{k^5}
    +\eta^2\frac{\frac12-3\mu^2}{k^3}
    \right].
    \label{eq:hilbcorr}
\end{equation}
At the same order we must keep the difference between $\Delta$ and $L^2k$. Since
$l(l+1)=L^2k_\perp^2-\tfrac14$, we have $\Delta=L^2\sqrt{k^2-1/(4L^2)}$, and with
$r=-L^2/\eta$,
\begin{equation}
    \frac{L^4}{2\Delta^3}\left(1+\frac{\Delta^2}{r^2}\right)
    =\frac{1}{2L^2}\left[
    F+\frac{1}{8L^2}\left(\frac{3}{k^5}+\frac{\eta^2}{k^3}\right)
    \right]
    +\mathcal{O}\!\left(L^{-6}\right).
    \label{eq:deltashift}
\end{equation}
This correction is isotropic. Adding \eqref{eq:hilbcorr} and
\eqref{eq:deltashift}, the subleading two-point function is
\begin{equation}
\begin{aligned}
    G_{\rm sub}
    =\frac{1}{2L^2}
    \int\frac{d^3\mathbf{k}}{(2\pi)^3}\,
    e^{i\mathbf{k}\cdot\Delta\mathbf{x}}
    \bigg\{
    \frac{1+k^2\eta^2}{k^3}
    +\frac{1}{L^2}
    \left[
    \frac{5\mu^2-1}{4k^5}
    +\eta^2\,\frac{1+3\mu^2}{12k^3}
    \right]
    \bigg\}.
\end{aligned}
\label{finaltwopoint}
\end{equation}
In \eqref{finaltwopoint}, the leading $dS_4$ piece and the subleading $k^{-5}$ piece are manifest. At late times, $\eta\to0$, the fractional correction to the power spectrum is
\begin{equation}
    \frac{\delta\mathcal P_\phi}{\mathcal P_\phi^{(0)}}=\frac{5\mu^2-1}{4(kL)^2}.
\end{equation}
\subsection{Geometry vs Inflaton}
To put into perspective the size of the correction of the inflaton, we also now compute the effect of the nontrivial spatial geometry, which also contributes  to the curvature perturbations. Our initial metric was a black hole in the nearly Nariai limit, which evolved into asymptotically dS space. 
The effect of transitions from different starting geometries were considered in \cite{Blanco_Pillado_2010, Graham_2010}. We follow a similar logic. Therefore we write the starting metric as a general $f(r)$ metric, close to the Nariai limit.
In general the line element is the familiar form,
\begin{equation}
    ds^2=-f(r)dt^2+\frac{dr^2}{f(r)}+b^2d\Omega_2^2,
\end{equation}
where $b$ is the physical radius of the two-sphere at the end of inflation.
In the large-$r$ region the constant-$r$ slices have topology
$\mathbb{R}\times S^2$, with areal radius $r=a(\eta)L$ and $a=L/|\eta|$, so that
\begin{equation}
    b=r(\eta_0)=\frac{L^2}{|\eta_0|},
\end{equation}
with $\eta_0$ the conformal time at the end of inflation.
Since the two-sphere leaves the Nariai region with a radius of order $L$, the
scale factor grows by $b/L$ during inflation, so that
\begin{equation}
    N_e=\log\left(\frac{b}{L}\right),
    \label{eq:Neb}
\end{equation}
and the two-sphere has comoving radius $L$.
To characterize the scalar perturbations, we use the scalar-vector-tensor (SVT) decomposition,
\begin{equation}
    ds^2=a^2\Big[-(1+2\Phi)\,d\eta^2+\big((1+2\zeta)\,\delta_{ij}+2\partial_i\partial_jE\big)dx^i dx^j\Big],
\end{equation}
Considering just the spatial part,
\begin{equation}
    \zeta=\frac{z^2-x^2-y^2}{4b^2},\qquad E=0.
\end{equation}
On sufficiently large angular scales, the Sachs--Wolfe
effect relates the primordial curvature perturbation
to the CMB temperature anisotropy \cite{Sachs:1967er},
\begin{equation}
    \left.\frac{\delta T}{T}\right|_{\text{geom}}
    \sim \zeta,
\end{equation}
up to constant factors.
Then,
\begin{equation}\label{eq:curv_pert}
    \left.\frac{\delta T}{T}\right|_{\text{geom}}\sim\frac{z^2-x^2-y^2}{4b^2}
\end{equation}
We can rewrite this in different ways. For example, using
\eqref{eq:Neb},
\begin{equation}
     \left.\frac{\delta T}{T}\right|_{\text{geom}}\sim\frac{1}{L^2}e^{-2N_e}\frac{z^2-x^2-y^2}{4}.
\end{equation}
For the purpose of comparing the effects,  we can express this geometric contribution in terms of the angular
size of the horizon on the two-sphere. For a sphere of physical radius $b$, a small angular separation $\theta$ corresponds to
a transverse physical distance $r^{\mathrm{phys}}=b\theta$.
We therefore define
\begin{equation}
    \theta_{\mathrm{hor}}
    \equiv
    \frac{r_{\mathrm{hor}}^{\mathrm{phys}}}{b}.
\end{equation}
In the flat-slicing coordinates of de Sitter space, the physical
horizon scale at conformal time $\eta_0$ is
\begin{equation}
    r_{\mathrm{hor}}^{\mathrm{phys}}
    = \frac{L}{|\eta_0|}x_{\mathrm{hor}}.
\end{equation}
Introducing $x_{\mathrm{hor}}=L\theta_{\mathrm{hor}}$, we obtain
\begin{equation}
    r_{\mathrm{hor}}^{\mathrm{phys}}
    = \frac{L^2}{|\eta_0|}\theta_{\mathrm{hor}}
    = b\theta_{\mathrm{hor}},
\end{equation}
where the final equality uses $b=L^2/|\eta_0|$.
Since the geometric curvature perturbation scales as
\begin{equation}
    \zeta_{\mathrm{geom}}
    \sim
    \frac{(r_{\mathrm{hor}}^{\mathrm{phys}})^2}{b^2},
\end{equation}
the corresponding temperature anisotropy is parametrically
\begin{equation}\label{eq:thetahor}
    \left.\frac{\delta T}{T}\right|_{\text{geom}}
    \sim \zeta_{\mathrm{geom}}
    \sim \theta_{\mathrm{hor}}^2.
\end{equation}
Let us now make contact with the inflaton contribution. Schematically it is of the form,
\begin{equation}
   \left\langle \frac{\delta T}{T}\frac{\delta T}{T}\right\rangle_{\delta\phi}\sim \frac{H^2}{\dot{\bar{\phi}}^2}G_{\mathrm{dS}}\left(1+\frac{\delta G_{\text{sub}}}{G_{\mathrm{dS}}}\right)
\end{equation}
where $G_{\text{sub}}$ corresponds to \eqref{finaltwopoint} and
$\delta G_{\rm sub}=G_{\rm sub}-G_{\mathrm{dS}}$.
The fractional correction scales as
\begin{equation}
    \frac{\delta G_{\text{sub}}}{G_{\mathrm{dS}}}
    \sim \frac{1}{(kL)^2}.
\end{equation}
Using the relation between the inflaton fluctuations and the
comoving curvature perturbation,
\begin{equation}
    \zeta_{\delta\phi}
    = -\frac{H}{\dot{\bar{\phi}}}\delta\phi,
\end{equation}
the corresponding curvature power spectrum satisfies
\begin{equation}
    \mathcal{P}_{\zeta}
    \sim
    \frac{H^2}{\dot{\bar{\phi}}^2}
    \mathcal{P}_{\delta\phi}.
\end{equation}
Consequently, the fractional correction is
\begin{equation}
    \frac{\delta\mathcal{P}_{\zeta}}
    {\mathcal{P}_{\zeta}^{(0)}}
    \sim \frac{1}{(kL)^2}.
\end{equation}
An important distinction to note is that the geometric contribution produces a temperature anisotropy directly, whereas the inflaton calculation gives a statistical variance of temperature fluctuations. Therefore we take the square-root and obtain,
\begin{equation}
    \left.\frac{\delta T}{T}\right|_{\delta\phi}
    \sim
    \sqrt{\mathcal{P}_{\zeta}^{(0)}}
    \left(1+\frac{\delta G_{\text{sub}}}{G_{\mathrm{dS}}}\right)^{1/2}.
\end{equation}
Expanding to leading order in the correction gives
\begin{equation}
    \delta\left(
    \frac{\delta T}{T}
    \right)_{\delta\phi}
    \sim
    \sqrt{\mathcal{P}_{\zeta}^{(0)}}
    \frac{1}{(kL)^2}.
\end{equation}
We now compare the temperature fluctuations arising from the
spatial geometry and the inflaton fluctuations.
The quadrupole is sourced by modes of comoving wavenumber
$k\sim1/x_{\mathrm{hor}}$, for which
$(kL)^{-2}\sim(x_{\mathrm{hor}}/L)^2=\theta_{\mathrm{hor}}^2$, so that
\begin{equation}
    \delta\left(\frac{\delta T}{T}\right)_{\delta\phi}
    \sim\sqrt{\mathcal{P}_{\zeta}^{(0)}}\,\theta_{\mathrm{hor}}^2 .
\end{equation}
Comparing this with \eqref{eq:thetahor},
we obtain the ratio of quadrupole corrections,
\begin{equation}
     \frac{\delta\left(\frac{\delta T}{T}\right)_{\delta\phi}}{ \left.\frac{\delta T}{T}\right|_{\text{geom}}}\sim\sqrt{\mathcal{P}_{\zeta}^{(0)}}
\label{Corrbound}
\end{equation}
This ratio will always be small, $ \frac{\delta\left(\frac{\delta T}{T}\right)_{\delta\phi}}{ \left.\frac{\delta T}{T}\right|_{\text{geom}}}\sim\sqrt{\mathcal{P}_{\zeta}^{(0)}}\approx5\times10^{-5}\ll1$, because the inflaton correction is suppressed by the amplitude of the primordial fluctuations, while the geometric contribution is not. 
\subsection{Quadrupole}
To make contact with observations, we can rewrite the temperature anisotropy in terms of multipole moments. The geometric perturbation contributes only to the monopole (which is unobservable) and the quadrupole, while the inflaton perturbation contributes to all multipoles. The curvature perturbation was found in \eqref{eq:curv_pert}. We can rewrite this in spherical coordinates as,
\begin{align}
    \zeta=&\frac{r_{\text{phys}}^2}{4b^2}\left(\cos^2\theta-\sin^2\theta\right)\\
    =&\frac{r_{\text{phys}}^2}{4b^2}\left(2\cos^2\theta-1\right)
\end{align}
Using the identities of Legendre polynomials,
\begin{equation}\label{eq:mon&quad}
    \zeta=-\frac{r_{\text{phys}}^2}{12b^2}+\frac{r_{\text{phys}}^2}{3b^2}P_2(\cos\theta)
\end{equation}
Where the first and second piece are exactly the monopole and the quadrupole. At this order, there is no dipole. Further, the temperature anisotropy can be expanded into spherical harmonics,
\begin{equation}\label{eq:Tempexp}
    \frac{\delta T}{T}(\hat{\mathbf{n}})
    =
    \sum_{\ell=0}^{\infty}
    \sum_{m=-\ell}^{\ell}
    a_{\ell m}Y_{\ell m}(\hat{\mathbf{n}}).
\end{equation}
The first few spherical harmonics are,
\begin{align}
    Y_{00}(\theta,\phi)
    &= \frac{1}{\sqrt{4\pi}},\\\nonumber
    Y_{10}(\theta,\phi)
    &= \sqrt{\frac{3}{4\pi}}\cos\theta,\\\nonumber
    Y_{20}(\theta,\phi)
    &= \sqrt{\frac{5}{16\pi}}
    \left(3\cos^2\theta-1\right).
\end{align}
Then the coefficients of \eqref{eq:Tempexp}
correspond to the terms in \eqref{eq:mon&quad}. The terms that contribute are the $Y_{00}$ and the $Y_{20}$ at this order. Then the coefficient for the quadrupole $a_{20}$ is,
\begin{equation}
    a_{20}=\sqrt{\frac{4\pi}{5}}\frac{r_{\text{phys}}^2}{3b^2}.
\end{equation}
The quadrupole contribution arising from the initial Nariai geometry imposes a lower bound on the duration of inflation.
Denoting the physical size of the observable region at reheating by
$R_{\mathrm{rh}}$, and evaluating both $r_{\rm phys}$ and $b$ at the end of
inflation, so that $r_{\rm phys}=R_{\rm rh}$ and, by \eqref{eq:Neb},
$b=Le^{N_e}$, we have
\begin{equation}
    a_{20}=\sqrt{\frac{4\pi}{5}}\frac{1}{3}
    \left(\frac{R_{\rm rh}}{L}\right)^2e^{-2N_e}.
\end{equation}
Requiring the geometric quadrupole to remain below a maximum amplitude $a_{20}^{\max}$, we obtain
\begin{equation}
    N_e \gtrsim
    \log\left(\frac{R_{\mathrm{rh}}}{L}\right)
    +\frac{1}{2}\log\left[
    \frac{\sqrt{4\pi/5}}{3a_{20}^{\max}}
    \right].
\end{equation}
Taking $a_{20}^{\max}\sim 10^{-5}$ as a representative threshold\footnote{The threshold $10^{-5}$ is motivated by the characteristic
fractional amplitude of the observed CMB temperature quadrupole
\cite{Planck:2019kim}} gives
\begin{equation}
    N_e \gtrsim
    \log\left(\frac{R_{\mathrm{rh}}}{L}\right) + 5~.
\end{equation}
Since $\log(R_{\rm rh}/L)$ is the number of e-folds needed for the observable
universe to originate from a single Hubble patch, the suppression of the
initial geometric anisotropy requires about five e-folds of inflation beyond
this minimum.
\\

The bound on the number of e-folds obtained from the geometric quadrupole may also constrain the observability of corrections to the scalar two-point function. Since both contributions are expected to be suppressed by inflationary expansion, satisfying the quadrupole constraint could result in the corrections to primordial fluctuations too small to detect.

\subsection{Other light particles}
 We may also consider the possibility that the massless scalar field is
identified with an axion or axion-like particle (ALP), which subsequently
constitutes part or all of the dark matter. If the field remains
sufficiently light during inflation, $m_a\ll H$, it acquires primordial
fluctuations that can later source cold-dark-matter (CDM) isocurvature
perturbations. In this scenario, the corrections to the scalar two-point
function inherited from the Nariai-to-$dS_4$ transition may leave imprints
on the isocurvature perturbations, in turn leaving observable signatures in
the CMB, particularly the dipole.
\\

We write the field at the end of inflation as
$\phi=\bar\phi_i+\delta\phi$, where $\bar\phi_i$ is the homogeneous initial
misalignment value and $\delta\phi$ are the fluctuations whose two-point
function $\langle\delta\phi\,\delta\phi\rangle$ we computed in
\eqref{finaltwopoint}. After inflation, once the Hubble rate drops below
the axion mass $m_a$, the field starts to oscillate in the quadratic
misalignment potential $V(\phi)=\tfrac12 m_a^2\phi^2$ and behaves as cold
dark matter, with energy density $\rho_a\propto\phi_i^2$. To linear order
in $\delta\phi/\bar\phi_i$,
\begin{equation}
    \frac{\delta\rho_a}{\bar\rho_a}
    =
    \frac{2\,\delta\phi}{\bar\phi_i}.
\end{equation}
The CDM isocurvature perturbation is defined as the entropy perturbation
between CDM and radiation,
\begin{equation}
    S_{\rm cdm}
    =
    \frac{\delta\rho_{\rm cdm}}{\bar\rho_{\rm cdm}}
    -\frac34\frac{\delta\rho_\gamma}{\bar\rho_\gamma},
\end{equation}
which on a hypersurface of uniform radiation density reduces to
$S_{\rm cdm}=\delta\rho_{\rm cdm}/\bar\rho_{\rm cdm}$ \cite{Marsh:2015xka}.
If axions make up a fraction
$F_a\equiv\bar\rho_a/\bar\rho_{\rm cdm}$ of the cold dark matter, then
$S_{\rm cdm}=F_a\,\delta\rho_a/\bar\rho_a$, and therefore
\begin{equation}
    \langle S_{\rm cdm} S_{\rm cdm} \rangle
    =
    \frac{4F_a^2}{\bar\phi_i^2}
    \langle \delta\phi\,\delta\phi \rangle.
\end{equation}
The isocurvature power spectrum is thus proportional to the scalar power
spectrum, and inherits the same fractional correction,
\begin{equation}
    \frac{\delta\mathcal P_S}{\mathcal P_S^{(0)}}
    =
    \frac{\delta\mathcal P_\phi}{\mathcal P_\phi^{(0)}}
    =
    \frac{5\mu^2-1}{4(kL)^2}.
\end{equation}
The corrections inherited from the initial Nariai geometry
therefore propagate directly into the primordial isocurvature
spectrum. These may be constrained through the CMB quadrupole
and higher multipoles, while measurements of the intrinsic
CMB dipole provide an additional probe of large-scale
isocurvature perturbations \cite{krywonos2024constraintscosmologylambdacdmkinetic}.
\\

Alternatively, the massless scalar may be an axion-like particle (ALP) that need not constitute dark matter, whose coupling to electromagnetism rotates the polarization of CMB photons (cosmic birefringence) by an angle proportional to the local field value. Anisotropic birefringence has recently been argued to discriminate between ultralight-axion and axionic-domain-wall explanations of the observed signal \cite{damico2026wadingstringbogcmb}. 

\section{Discussion}

In this paper we computed the observable effects of the initial conditions of our universe, keeping in mind the Hartle--Hawking proposal. We supposed that we began from the Nariai saddle whose Euclidean continuation is $S^2\times S^2$. This is also the second most dominant saddle in the wavefunction, with the most dominant one being the $\mathbb CP^2$, both after the $S^4$ \cite{Anninos:2025partition}. From the $S^2\times S^2$, part of the geometry evolves into $dS_4$. 
\\

Then we computed the two point function of the probe scalar field in the CMB and calculated the effect of this transition. There are two effects, the effect due to the inflaton, and the effect due to the curvature. For the effect due to the inflaton, special care needed to be taken with the continuation of the fields from $dS_2\times S^2$ to $dS_4$. To do this, we defined an intermediate region controlled by the WKB approximation to the field's wave equation. Finally we computed the effect of the inflaton. In doing so, we made the approximation in \eqref{eq:epsilonzero}. It would be interesting to see what happens if this approximation was not taken. We noted that the inflaton effect was significantly suppressed compared to the effect of the curvature. We show this in \eqref{Corrbound}. 
This is interesting because the ratio is set only by the amplitude of the primordial fluctuations, $\sqrt{\mathcal P_\zeta}$, and not by the size of the initial two-sphere or the duration of inflation.
\\

The possibility of observing signatures of nontrivial cosmic topology has recently been investigated by the COMPACT Collaboration \cite{COMPACT1, COMPACT2, COMPACT3, COMPACT4}. In particular, their studies demonstrate how global spatial topology can imprint characteristic correlations in the CMB spherical-harmonic coefficients, including off-diagonal contributions to the covariance matrix $\langle a_{\ell m}a_{\ell' m'}^*\rangle$. Although our scenario differs from the compact spatial topologies considered in these works, it similarly explores how information about the geometry of the early universe may survive in late-time cosmological observables. In our case, the initial Nariai geometry introduces a preferred spatial direction, and the resulting anisotropic corrections to the scalar two-point function could lead to correlations between different CMB multipoles. In particular, the quadrupolar angular dependence of the correction suggests couplings between $\ell$ and $\ell\pm2$, provided the scalar perturbations are transferred to cosmological observables.
\\

More broadly, our results contribute to the question of how the topology and geometry of the initial no-boundary saddle influence late-time cosmological observables. Recent work by Godet
\cite{Godet:2026topology} investigated the no-boundary wavefunction for inflation with toroidal spatial topology, demonstrating how the choice of topology can significantly alter the predicted inflationary history. They computed corrections to the CMB power spectrum arising from fluctuations of the torus moduli, after summing over the possible fillings of the torus and integrating over its shape moduli. The interpretation of such sums in terms of decohered semiclassical geometries remains an interesting question. Furthermore, since a fixed toroidal geometry generally breaks rotational invariance, the angular power spectrum $C_\ell$ does not capture the full information contained in the CMB correlations. As emphasized in studies by the COMPACT Collaboration \cite{COMPACT1,COMPACT2}, the full covariance matrix $\langle a_{\ell m}a_{\ell' m'}^*\rangle$ provides a more complete characterization of the signatures of nontrivial spatial topology. 
Our work is then complementary, in which the initial geometry contains a two-sphere, and the resulting corrections can be traced through the evolution of scalar modes into the asymptotic de Sitter region.
\\

Another natural direction is to move beyond the
semiclassical approximation to the no-boundary
wavefunction. Turiaci and Wu
\cite{Turiaci:2025wavefunction} studied the quantum wavefunction of a universe with spatial topology $S^1\times S^2$, computing one-loop gravitational corrections and examining their importance for the structure and norm of the no-boundary state. Their analysis highlights the significance of quantum effects in geometries closely related to the Nariai saddle. It would therefore be interesting to determine how such corrections modify the initial quantum state
and whether they leave observable signatures in
late-time correlation functions.
\\

The role of the gravitational path integral is further emphasized by the recent analysis of Cotler et al. \cite{Cotler:2026runaways}, who identified families of saddles whose contributions to the no-boundary wavefunction grow with geometric parameters of the late-time boundary. These results raise questions
about the normalizability of the wavefunction and
the selection of contributing saddles. An interesting possibility is that different choices of integration contour, or the inclusion of additional semiclassical and nonperturbative contributions, could change the relative weights of the initial geometries and consequently their predicted observational signatures.
\\

An additional subtlety concerns the phase of the Euclidean gravitational path integral, which can depend on the spectrum of fluctuations around a given saddle. Recent works \cite{Shi:2025gravitationalPhase, Ivo:2025yek} investigated the phases associated with gravitational saddles, including product geometries such as $S^2\times S^2$. In particular, \cite{Ivo:2025yek} demonstrated how these phases can be understood in terms of negative modes of the fluctuation operator, which admit an interpretation as physical instabilities in the dimensionally reduced de Sitter theory. This highlights that the semiclassical contribution of a given geometry is characterized not only by its on-shell action but also by its fluctuation spectrum and the associated phase.
\\

Finally, an interesting extension would be to investigate fluctuations of other fields, including gravitational degrees of freedom. In particular, the near-Nariai geometry admits a dimensional reduction to a two-dimensional dilaton-gravity theory closely related to de Sitter JT gravity, providing a simplified setting in which semiclassical and quantum gravitational observables can be studied analytically \cite{Maldacena:2019cbz, Saad:2019lba, Cotler:2024dsJT, Mertens:2022irh}. A natural direction would be to investigate correlation functions involving the dilaton, which encodes fluctuations of the transverse two-sphere, and determine whether they retain information about the initial no-boundary saddle. More generally, our results suggest that contributions from distinct gravitational saddles to the no-boundary wavefunction can leave imprints on late-time cosmological observables. In this sense, the corrections to the scalar two-point function obtained here provide a concrete example of how the nonperturbative saddle structure of the gravitational path integral may become observationally accessible. Understanding how further nonperturbative effects, including contributions from additional saddles and quantum corrections, modify these signatures would be an interesting direction for future work.

\section*{Acknowledgements}
The authors would like to thank Diego Hofman, Dio Anninos, Damian Galante and Alessandro Fumagalli for useful discussions and comments.  BF is partially supported by Heising-Simons Foundation ‘Observational Signatures
of Quantum Gravity’ QuRIOS collaboration grant.
\appendix
\section{Verifying the $dS_2$ two-point function} \label{dS2check}
In this Appendix we provide the full computation of the results in Section~\ref{sec:verifying2point}. We start by expanding the field into modes. In region I,
\begin{equation}
    \phi(x,\tau,\Omega)\big|_{I}=\sum_{l,m}\int_{0}^{\infty}d\omega \sum^{4}_{i=1}\left(a^{i}_{\omega lm}\,v^{i,lm}_{\omega,I}(x,\tau,\Omega)+a^{\dagger, i}_{\omega lm}\,v^{*i,lm}_{\omega,I}(x,\tau,\Omega)\right),
\end{equation}
and similarly in regions II and III with $v^{i,lm}_{\omega,II}$ and $v^{i,lm}_{\omega,III}$. The operators satisfy
\begin{equation}
    \big[a^{i}_{\omega lm},a^{\dagger,i'}_{\omega' l'm'}\big]=\delta(\omega-\omega')\,\delta_{ll'}\,\delta_{mm'}\,\delta_{ii'},
\end{equation}
The two-point function in region I therefore reduces to a single integral over $\omega$,
\begin{equation}\label{two-point}
    \langle \phi^{lm,I}(x_1,\tau_1,\Omega_1)\,\phi^{l'm',I}(x_2,\tau_2,\Omega_2)\rangle
    =\delta_{ll'}\delta_{mm'}\int_{0}^{\infty}d\omega \sum_{i=1}^{4}v^{i,lm}_{\omega,I}(x_1,\tau_1,\Omega_1)\,v^{*i,lm}_{\omega,I}(x_2,\tau_2,\Omega_2) .
\end{equation}
We set $\tau_1=\tau_2$ to compute an equal-time correlator. Recall the asymptotic limits of the
Legendre function,
\begin{equation}
    P^{i\omega}_{\nu}(x)\big|_{x\rightarrow 1}\rightarrow \frac{1}{\Gamma(1-i\omega)}\left(\frac{1+x}{1-x}\right)^{i\omega/2},
\end{equation}
\begin{equation}\label{legendre8}
\begin{aligned}
    P^{i\omega}_{\nu}(x)\big|_{x\rightarrow -1}\rightarrow{}&-\frac{\sin(\pi\nu)\,\Gamma(i\omega)}{\pi}\left[\frac{1+x}{1-x}\right]^{-i\omega/2}\\
    &+\frac{\Gamma(-i\omega)}{\Gamma(-\nu-i\omega)\,\Gamma(1+\nu-i\omega)}\left[\frac{1+x}{1-x}\right]^{i\omega/2}.
\end{aligned}
\end{equation}
Putting in the relevant mode functions and summing over $m$,
we get
\begin{align}
    &\sum_{m}\langle\phi^{lm,I}(x_1,\Omega_1)\,\phi^{lm,I}(x_2,\Omega_2)\rangle
    \nonumber\\
    &\quad=\frac{2l+1}{4\pi}P_l(\cos\theta)\!\int_{0}^{\infty}d\omega\,\chi\chi^{*}\Big[
    P^{i\omega}_{\nu}(x_1)\overline{P^{i\omega}_{\nu}(x_2)}+e^{-2\pi\omega}\,\overline{P^{i\omega}_{\nu}(x_1)}P^{i\omega}_{\nu}(x_2)
    \nonumber\\
    &\qquad\qquad+P^{i\omega}_{\nu}(-x_1)\overline{P^{i\omega}_{\nu}(-x_2)}+e^{-2\pi\omega}\,\overline{P^{i\omega}_{\nu}(-x_1)}P^{i\omega}_{\nu}(-x_2)\Big],
    \label{eq:twopt_regionI}
\end{align}
where
\begin{equation}
    \chi\chi^{*}=\frac{1}{4\pi\omega}\,\frac{1}{1-e^{-2\pi\omega}}\left|\frac{\Gamma(-\nu-i\omega)\Gamma(1+\nu-i\omega)}{\Gamma(-i\omega)}\right|^2 ,
\end{equation}
and we have used the addition theorem
\begin{equation}
    \sum_{m=-l}^{l}Y^{lm}(\Omega_1)\overline{Y^{lm}(\Omega_2)}
    =\sum_{m=-l}^{l}\overline{Y^{lm}(\Omega_1)}Y^{lm}(\Omega_2)
    =\frac{2l+1}{4\pi}P_l(\cos\theta),
\end{equation}
with $\theta$ the angle between $\Omega_1$ and $\Omega_2$. This is needed because $v^{1,2}$ carry $Y^{lm}$
while $v^{3,4}$ carry $\overline{Y^{lm}}$. We write the integral multiplying $\frac{2l+1}{4\pi}P_l(\cos\theta)$ as
$G_l(x_1,x_2)$; it is the two-point function of the two-dimensional field at fixed $l$.
To anchor at the antipodal points, we take $x_1\to1$ and $x_2\to-1$. Using the asymptotic
limits~\eqref{legendre8}, multiplying by the prefactor appearing in $\chi$, and defining the shorthand for the prefactors,
\begin{equation}
    E_\omega=\frac{\Gamma(-\nu-i\omega)\Gamma(1+\nu-i\omega)}{\Gamma(1-i\omega)\Gamma(-i\omega)},
    \qquad
    F_\omega=-\frac{\sin(\pi\nu)\,\Gamma(i\omega)}{\pi}\,\frac{\Gamma(-\nu-i\omega)\Gamma(1+\nu-i\omega)}{\Gamma(-i\omega)} ,
\end{equation}
We approach the antipodal points symmetrically, $x_1=x$ and $x_2=-x$ with $x\to1$. The four products combine into
\begin{align}
    &\left|\frac{\Gamma(-\nu-i\omega)\Gamma(1+\nu-i\omega)}{\Gamma(-i\omega)}\right|^2
    \Big[P^{i\omega}_{\nu}(x_1)\overline{P^{i\omega}_{\nu}(x_2)}+P^{i\omega}_{\nu}(-x_1)\overline{P^{i\omega}_{\nu}(-x_2)}\Big]
    \nonumber\\
    &\qquad=E_\omega\left(\frac{1+x}{1-x}\right)^{i\omega}+\overline{E_\omega}\left(\frac{1+x}{1-x}\right)^{-i\omega}
    +\Big(E_\omega\overline{F_\omega}+F_\omega\overline{E_\omega}\Big).
\end{align}
The last bracket vanishes. Using $\Gamma(i\omega)\Gamma(1-i\omega)=\pi/\sin(i\pi\omega)$ and
$\sin(\pi\nu)=-\cosh(\pi\kappa)$ for $\nu=-\tfrac12+i\kappa$,
\begin{equation}
    \frac{F_\omega}{E_\omega}=-\frac{\sin(\pi\nu)\,\Gamma(i\omega)\Gamma(1-i\omega)}{\pi}
    =-\frac{\sin(\pi\nu)}{\sin(i\pi\omega)}
    =-i\,\frac{\cosh(\pi\kappa)}{\sinh(\pi\omega)} ,
\end{equation}
which is purely imaginary, so $E_\omega\overline{F_\omega}=|E_\omega|^2\,\overline{(F_\omega/E_\omega)}$ is
purely imaginary as well. The product is therefore real,
\begin{equation}
    2\,\mathrm{Re}\!\left[E_\omega\left(\frac{1+x}{1-x}\right)^{i\omega}\right],
\end{equation}
so the $e^{-2\pi\omega}$ terms, which are its complex conjugates, are equal to it. The thermal factors
combine as
\begin{equation}
    \frac{1+e^{-2\pi\omega}}{1-e^{-2\pi\omega}}=\coth(\pi\omega),
\end{equation}
and the two-point function becomes
\begin{equation}
    G_l\big|_{\rm antipodal}
    =\lim_{x\to1}\int_{0}^{\infty}\frac{d\omega}{4\pi\omega}\,\coth(\pi\omega)\;
    2\,\mathrm{Re}\!\left[E_\omega\left(\frac{1+x}{1-x}\right)^{i\omega}\right].
    \label{eq:antipodal_integral}
\end{equation}
The modulus of $E_\omega$ is given by using $\Gamma$-function identities,
\begin{equation}
    \left|\frac{\Gamma(-\nu-i\omega)\Gamma(1+\nu-i\omega)}{\Gamma(1-i\omega)\Gamma(-i\omega)}\right|^2=\frac{2\sinh^2(\pi\omega)}{\cosh(2\pi\kappa)+\cosh(2\pi \omega)} ,
\end{equation}
where we have rewritten $\nu=-\frac{1}{2}+i\kappa$ to use the formulae.
As $x\to1$, the factor $\left(\frac{1+x}{1-x}\right)^{i\omega}=\exp\!\left[i\omega\ln\frac{1+x}{1-x}\right]$ oscillates
arbitrarily fast in $\omega$, since $\ln\frac{1+x}{1-x}\to\infty$. By the Riemann--Lebesgue lemma\footnote{The Riemann--Lebesgue lemma states that if $f$ is absolutely integrable, $\int|f(\omega)|\,d\omega<\infty$,
then $\lim_{\lambda\to\infty}\int f(\omega)\,e^{i\lambda\omega}\,d\omega=0$, and likewise with $\cos(\lambda\omega)$ or
$\sin(\lambda\omega)$ in place of $e^{i\lambda\omega}$.
Here $\lambda=\ln\frac{1+x}{1-x}\to\infty$ as $x\to1$. The lemma does not apply to terms that are not absolutely
integrable, such as the $1/\omega$ term at $\omega=0$, which is why that term survives.}, only the
behaviour of the integrand at $\omega\to0$ contributes. Since $1/\Gamma(-i\omega)=-i\omega+\mathcal{O}(\omega^2)$
and $\Gamma(-\nu)\Gamma(1+\nu)=-\pi/\sin(\pi\nu)=\pi/\cosh(\pi\kappa)$,
\begin{equation}
    E_\omega=-i\omega\,\frac{\pi}{\cosh\pi\kappa}+\mathcal{O}(\omega^2),
\end{equation}
in agreement with the small-$\omega$ limit of the identity above, $|E_\omega|^2\to\pi^2\omega^2/\cosh^2(\pi\kappa)$.
Together with $\coth(\pi\omega)/(4\pi\omega)=1/(4\pi^2\omega^2)+\mathcal{O}(1)$, the integrand near $\omega=0$ is
\begin{equation}
    \frac{\coth(\pi\omega)}{4\pi\omega}\;2\,\mathrm{Re}\!\left[E_\omega\left(\frac{1+x}{1-x}\right)^{i\omega}\right]
    =\frac{1}{2\pi\,\omega\,\cosh(\pi\kappa)}\,\sin\!\left(\omega\ln\frac{1+x}{1-x}\right)+\big(\text{terms regular at }\omega=0\big).
\end{equation}
The regular terms vanish as $x\to1$. Using
$\int_0^\infty d\omega\,\sin\!\left(\omega\ln\frac{1+x}{1-x}\right)/\omega=\pi/2$, valid for any $0<x<1$, we get
\begin{equation}\label{approxresult8}
    G_l\big|_{\rm antipodal}=\frac{1}{2\pi\cosh(\pi\kappa)}\cdot\frac{\pi}{2}=\frac{1}{4\cosh(\pi\kappa)} .
\end{equation}
This exactly matches the standard $dS_2$ result in Section~\ref{sec:verifying2point}.

\section{Coordinate transformations}\label{app:coordtransform}
In this appendix we outline the coordinate transformation from the large-$r$ metric to the flat slicing metric. Recall that the asymptotic large-$r$ metric is,
\begin{equation}
\label{eq:large_r_metric}
    ds^2
    \simeq
    \frac{r^2}{L^2}\,dt^2
    -
    \frac{L^2}{r^2}\,dr^2
    +
    r^2 d\Omega_2^2.
\end{equation}
Notice that in this region $r$ is timelike, whereas $t$ is
spacelike. We now introduce the conformal-time coordinate
\begin{equation}
\label{eq:eta_r_relation}
    \eta
    =
    -\frac{L^2}{r}.
\end{equation}
It follows that
\begin{equation}
    r=-\frac{L^2}{\eta},
    \qquad
    dr=\frac{L^2}{\eta^2}\,d\eta,
\end{equation}
and hence
\begin{equation}
    r^2=\frac{L^4}{\eta^2}.
\end{equation}
The radial part of the metric transforms according to
\begin{align}
    -\frac{L^2}{r^2}\,dr^2
    &=
    -\frac{L^2}{L^4/\eta^2}
    \left(
        \frac{L^2}{\eta^2}
    \right)^2
    d\eta^2
    \nonumber\\
    &=
    -\frac{L^2}{\eta^2}\,d\eta^2.
\end{align}
Similarly, the $t$-dependent term becomes
\begin{align}
    \frac{r^2}{L^2}\,dt^2
    &=
    \frac{L^4/\eta^2}{L^2}\,dt^2
    \nonumber\\
    &=
    \frac{L^2}{\eta^2}\,dt^2,
\end{align}
while the angular part gives
\begin{equation}
    r^2d\Omega_2^2
    =
    \frac{L^4}{\eta^2}d\Omega_2^2
    =
    \frac{L^2}{\eta^2}
    L^2d\Omega_2^2.
\end{equation}
Therefore, the asymptotic metric can be written as
\begin{equation}
\label{eq:asymptotic_conformal_metric}
    \boxed{
    ds^2
    \simeq
    \frac{L^2}{\eta^2}
    \left[
        -d\eta^2
        +dt^2
        +L^2d\Omega_2^2
    \right].
    }
\end{equation}
Now we have shown that the geometry of the constant time slices is 
\begin{equation}
    \mathbb{R}_t\times S^2.
\end{equation}
as desired.
To make contact with the usual flat slicing of de Sitter space,
we consider a local patch of the two-sphere. Writing
\begin{equation}
    d\Omega_2^2
    =
    d\theta^2
    +
    \sin^2\theta\,d\phi^2,
\end{equation}
and expanding about a point on the sphere, for example the north
pole $\theta\ll1$, gives
\begin{equation}
    \sin\theta\simeq\theta,
\end{equation}
so that
\begin{equation}
    d\Omega_2^2
    \simeq
    d\theta^2+\theta^2d\phi^2.
\end{equation}
We now introduce local transverse coordinates
\begin{equation}
    \varrho=L\theta,
\end{equation}
such that
\begin{equation}
    d\varrho=L\,d\theta.
\end{equation}
It follows that
\begin{align}
    L^2d\Omega_2^2
    &\simeq
    L^2d\theta^2
    +
    L^2\theta^2d\phi^2
    \nonumber\\
    &=
    d\varrho^2+\varrho^2d\phi^2.
\end{align}
Introducing local Cartesian coordinates
\begin{equation}
    x_\perp^1=\varrho\cos\phi,
    \qquad
    x_\perp^2=\varrho\sin\phi,
\end{equation}
we have
\begin{equation}
    d\varrho^2+\varrho^2d\phi^2
    =
    (dx_\perp^1)^2+(dx_\perp^2)^2
    \equiv d\mathbf{x}_\perp^2.
\end{equation}
Since the Schwarzschild coordinate $t$ is spacelike in the
asymptotic region, it supplies the third spatial direction. We
therefore define
\begin{equation}
    x_\parallel=t.
\end{equation}
Consequently,
\begin{equation}
    dt^2+L^2d\Omega_2^2
    \simeq
    dx_\parallel^2+d\mathbf{x}_\perp^2
    \equiv d\mathbf{x}^2.
\end{equation}

The asymptotic metric therefore takes the locally flat-slicing form
\begin{equation}
\label{eq:flat_slicing_local}
    \boxed{
    ds^2
    \simeq
    \frac{L^2}{\eta^2}
    \left(
        -d\eta^2+d\mathbf{x}^2
    \right),
    }
\end{equation}
where
\begin{equation}
    \eta=-\frac{L^2}{r},
    \qquad
    \mathbf{x}
    =
    \left(
        t,x_\perp^1,x_\perp^2
    \right).
\end{equation}
\paragraph{Momentum identification.}

The asymptotic coordinate transformation also determines the
corresponding momentum variables. In the locally flat de Sitter
patch, the spatial coordinates are
\begin{equation}
    \mathbf{x}
    =
    \left(
        x_{\parallel},
        \mathbf{x}_{\perp}
    \right),
    \qquad
    x_{\parallel}=t,
\end{equation}
so that the momentum vector may be decomposed as
\begin{equation}
    \mathbf{k}
    =
    \left(
        k_{\parallel},
        \mathbf{k}_{\perp}
    \right),
    \qquad
    k^2
    =
    k_{\parallel}^2+k_{\perp}^2.
\end{equation}
Since the original modes depend on the Schwarzschild coordinate
$t$ through
\begin{equation}
    e^{-i\omega_t t},
\end{equation}
and $t$ becomes a spatial coordinate in the asymptotic region, its
conjugate frequency is identified with the longitudinal
momentum $k_{\parallel}=\omega_t.$ Then, 
\begin{equation}
    e^{-i\omega_t(t_1-t_2)}
    =
    e^{-ik_{\parallel}\Delta x_{\parallel}},
    \qquad
    \Delta x_{\parallel}=t_1-t_2.
\end{equation}

The transverse momentum follows from the large-$l$ limit of the
spherical harmonics. Since the local transverse
separation is
\begin{equation}
    \varrho=L\theta,
\end{equation}
the Hilb asymptotic formula gives
\begin{equation}
    P_l(\cos\theta)
    \simeq
    J_0\left[\left(l+\frac12\right)\theta\right]
    =
    J_0\left(k_{\perp}\varrho\right),
\end{equation}
given that $ k_{\perp}=\frac{l+\frac12}{L}.$ Thus,
\begin{equation}
    l+\frac12=Lk_{\perp},
\end{equation}
and consequently
\begin{equation}
    l(l+1)
    =
    \left(l+\frac12\right)^2-\frac14
    =
    L^2k_{\perp}^2-\frac14.
\end{equation}
The momentum appearing in the locally flat de Sitter patch is
therefore
\begin{equation}
    k^2=k_{\parallel}^2+k_{\perp}^2=
        \omega_t^2+k_{\perp}^2.   
\end{equation}
With these identifications, the quantity
\begin{equation}
    \Delta
    =
    L\sqrt{l(l+1)+L^2\omega_t^2}
\end{equation}
can be rewritten as
\begin{align}
    \Delta
    &=
    L\sqrt{
        L^2k_{\perp}^2
        -\frac14
        +L^2k_{\parallel}^2
    }
    \nonumber\\
    &=
    L^2
    \sqrt{
        k_{\perp}^2+k_{\parallel}^2
        -\frac{1}{4L^2}
    }.
\end{align}

\newpage
\bibliography{references_cleaned}

\end{document}